\documentclass{SciPost}

\hypersetup{
    colorlinks,
    linkcolor={red!50!black},
    citecolor={blue!50!black},
    urlcolor={blue!80!black}
}

\usepackage[bitstream-charter]{mathdesign}
\DeclareSymbolFont{usualmathcal}{OMS}{cmsy}{m}{n}
\DeclareSymbolFontAlphabet{\mathcal}{usualmathcal}

\usepackage{booktabs}
\usepackage{tabularx}
\usepackage{rotating}
\usepackage{placeins}
\usepackage{array}
\usepackage{textcomp}
\usepackage{newunicodechar}

\newunicodechar{σ}{\ensuremath{\sigma}}
\newunicodechar{Ω}{\ensuremath{\Omega}}
\newunicodechar{Σ}{\ensuremath{\Sigma}}
\newunicodechar{Δ}{\ensuremath{\Delta}}
\newunicodechar{Γ}{\ensuremath{\Gamma}}
\newunicodechar{λ}{\ensuremath{\lambda}}
\newunicodechar{μ}{\ensuremath{\mu}}
\newunicodechar{π}{\ensuremath{\pi}}
\newunicodechar{τ}{\ensuremath{\tau}}
\newunicodechar{φ}{\ensuremath{\varphi}}
\newunicodechar{ε}{\ensuremath{\varepsilon}}
\newunicodechar{∞}{\ensuremath{\infty}}
\newunicodechar{∑}{\ensuremath{\sum}}
\newunicodechar{∂}{\ensuremath{\partial}}
\newunicodechar{ħ}{\ensuremath{\hbar}}
\newunicodechar{−}{\ensuremath{-}}
\newunicodechar{±}{\ensuremath{\pm}}
\newunicodechar{×}{\ensuremath{\times}}
\newunicodechar{·}{\ensuremath{\cdot}}
\newunicodechar{≤}{\ensuremath{\le}}
\newunicodechar{≥}{\ensuremath{\ge}}
\newunicodechar{≈}{\ensuremath{\approx}}
\newunicodechar{→}{\ensuremath{\to}}
\newunicodechar{′}{\ensuremath{'}}
\newunicodechar{†}{\ensuremath{\dagger}}
\newunicodechar{…}{\ldots}
\newunicodechar{½}{\ensuremath{\tfrac12}}
\newunicodechar{ẑ}{\ensuremath{\hat z}}
\newunicodechar{⁰}{\textsuperscript{0}}
\newunicodechar{¹}{\textsuperscript{1}}
\newunicodechar{²}{\textsuperscript{2}}
\newunicodechar{³}{\textsuperscript{3}}
\newunicodechar{⁴}{\textsuperscript{4}}
\newunicodechar{⁵}{\textsuperscript{5}}
\newunicodechar{⁷}{\textsuperscript{7}}
\newunicodechar{⁸}{\textsuperscript{8}}
\newunicodechar{⁻}{\textsuperscript{\textminus}}
\newunicodechar{₁}{\textsubscript{1}}
\newunicodechar{₂}{\textsubscript{2}}
\newunicodechar{₃}{\textsubscript{3}}
\newunicodechar{Å}{\AA}

\fancypagestyle{SPstyle}{
\fancyhf{}
\lhead{\colorbox{scipostblue}{\bf \color{white} ~SciPost Physics Codebases }}
\rhead{{\bf \color{scipostdeepblue} ~Submission }}

\fancyfoot[C]{\textbf{\thepage}}
}

\begin{document}

\pagestyle{SPstyle}

\begin{center}{\Large \textbf{\color{scipostdeepblue}{
PRAYOGA: an open, reproducible web platform from density functional theory and phonons to Berry-phase and transport properties\\
}}}\end{center}

\begin{center}\textbf{
Sundeep Kapila\textsuperscript{1,2$\star$} and
Bhaskaran Muralidharan\textsuperscript{1$\dagger$}
}\end{center}

\begin{center}
{\bf 1} Department of Electrical Engineering, Indian Institute of Technology Bombay, Powai, Mumbai 400076, India
\\
{\bf 2} Swasth Foundation, Aarey Colony, Mumbai 400065, India
\\[\baselineskip]
$\star$ \href{mailto:sundeep.kapila@swasth.org}{\small sundeep.kapila@swasth.org}\,,\quad
$\dagger$ \href{mailto:bm@ee.iitb.ac.in}{\small bm@ee.iitb.ac.in}
\end{center}

\section*{\color{scipostdeepblue}{Abstract}}
\textbf{\boldmath{%
PRAYOGA is an open-source web platform that takes a material from a density functional theory (DFT) calculation to its phonons and to Berry-phase and transport properties, a chain of codes whose separate inputs, conventions and failure modes make results hard to reproduce and to teach. It runs on a shared server or on the user's own hardware: Quantum ESPRESSO band structures, relaxations and phonons (by density functional perturbation theory or by finite displacements with phonopy), tight-binding models from Slater–Koster fits or Wannier90, and Berry curvature, Chern numbers, anomalous and spin Hall conductivities and Boltzmann transport on interchangeable engines (native, WannierBerri, postw90). Three plain recipe files record every input, so a result can be rerun and checked against stored values. Engines agree to 0.4\% or better on the same model; the two phonon methods agree to within 2\,cm$^{-1}$ once the supercell contains the path's points, and both match experiment for Si and MgO, as DFPT does for Ni and for most modes of Fe. The cross-checks show where method choices change an answer. Classes, assignments and illustrative projects support teaching.
}}

\vspace{\baselineskip}

\noindent\textcolor{white!90!black}{%
\fbox{\parbox{0.975\linewidth}{%
\textcolor{white!40!black}{\begin{tabular}{lr}%
  \begin{minipage}{0.55\linewidth}%
    {\small Copyright attribution to authors. \newline
    This work is a submission to SciPost Physics Codebases. \newline
    License information to appear upon publication. \newline
    Publication information to appear upon publication.}
  \end{minipage} & \begin{minipage}{0.33\linewidth}
    {\small Received Date \newline Accepted Date \newline Published Date}%
  \end{minipage}
\end{tabular}}
}}
}

\vspace{10pt}
\noindent\rule{\textwidth}{1pt}
\tableofcontents
\noindent\rule{\textwidth}{1pt}
\vspace{10pt}

\section{Introduction}\label{sec:intro}

Berry-phase quantities such as the anomalous and spin Hall conductivities, Chern numbers and valley-contrasting responses are now routine targets of first-principles work on quantum materials~\cite{Xiao2010}. The standard route starts from a density functional theory (DFT) calculation, builds a compact tight-binding model from it, by maximally localised Wannier functions~\cite{MarzariVanderbilt1997,Souza2001,Marzari2012} or by fitting Slater–Koster parameters~\cite{SlaterKoster1954}, and evaluates Kubo-type formulas on dense Brillouin-zone meshes~\cite{Yao2004,Wang2006,Guo2008,Qiao2018}. The same model then feeds semiclassical Boltzmann transport~\cite{Pizzi2014,Madsen2018}.

Each link of this chain has mature open-source codes: Quantum ESPRESSO~\cite{Giannozzi2009,Giannozzi2017} for the DFT step, Wannier90 and postw90~\cite{Mostofi2014,Pizzi2020} for Wannier functions and their properties, WannierBerri~\cite{Tsirkin2021} for fast Berry-phase interpolation, and WannierTools, Z2Pack and PAOFLOW~\cite{Wu2018,Gresch2017,Cerasoli2021} for topology and related analyses. The codes do not share inputs or conventions. Energies are referred to different zeros, the spin current has more than one definition~\cite{Qiao2018,Ryoo2019}, units and sign conventions differ, and the hand-over between codes is usually a set of personal scripts. A result therefore depends on choices that are rarely written down, and two engines are seldom run on the same model to see whether they agree. Verification studies of DFT codes have shown how much such cross-checks reveal~\cite{Lejaeghere2016,Bosoni2024}.

Workflow managers address provenance and automation for high-throughput studies~\cite{Huber2020,Mathew2017}, and web front ends such as AiiDAlab and Materials Cloud open selected workflows to non-programmers~\cite{Yakutovich2021,Talirz2020}. What is still missing is a single environment in which a researcher or a student can go from a crystal structure to a converged Berry-phase or transport property, choose the engine for each property, compare engines on the same model, and hand the whole calculation to someone else as a few readable files.

Here we present PRAYOGA (Platform for Research and Academia: Yoga of Gyana and Application), an open-source web platform for this chain (Fig.~\ref{fig1}). Its main contributions are:

\begin{enumerate}
\item one web application, deployable with Docker on a laptop, a group server or a hosted service, in which every calculation is a queued, stoppable job with its inputs, versions and results stored together, and in which research groups and classes share one installation;
\item DFT runs that cover what the later steps need, including relaxation, continuation of a converged self-consistent field (SCF), and phonons by two independent methods behind one input block, with the cost of a run estimated before it is accepted;
\item a common model format shared by Slater–Koster and Wannier models, so every property calculator and engine accepts either;
\item three plain recipe files, for the DFT run, the Wannier run and the property calculations, as the unit of reproducibility, with regression and validation checks stored inside the recipes;
\item systematic cross-validation, between engines on the same models and between the two phonon methods on the same crystals, and what those checks show about where method choices change a result;
\item libraries of illustrative projects, classes and assignments for teaching.
\end{enumerate}

PRAYOGA is released under the GNU Affero General Public License v3.0 or later. The physics of EuMn₂Bi₂ used here as a worked example is reported separately~\cite{KapilaEuMn2Bi2}; this paper describes the platform and reuses those calculations only to show the chain end to end.

Section~\ref{sec:platform} describes the platform and its modules, Sec.~\ref{sec:recipes} the recipe files, and Sec.~\ref{sec:validation} the validation, including what cross-checking revealed. Section~\ref{sec:eumn2bi2} runs the whole chain on EuMn₂Bi₂, Sec.~\ref{sec:teaching} describes the teaching features, and Sec.~\ref{sec:methods} gives the implementation details.

\section{Platform and workflow}\label{sec:platform}

\begin{figure}[tbp]
\centering
\includegraphics[width=\textwidth]{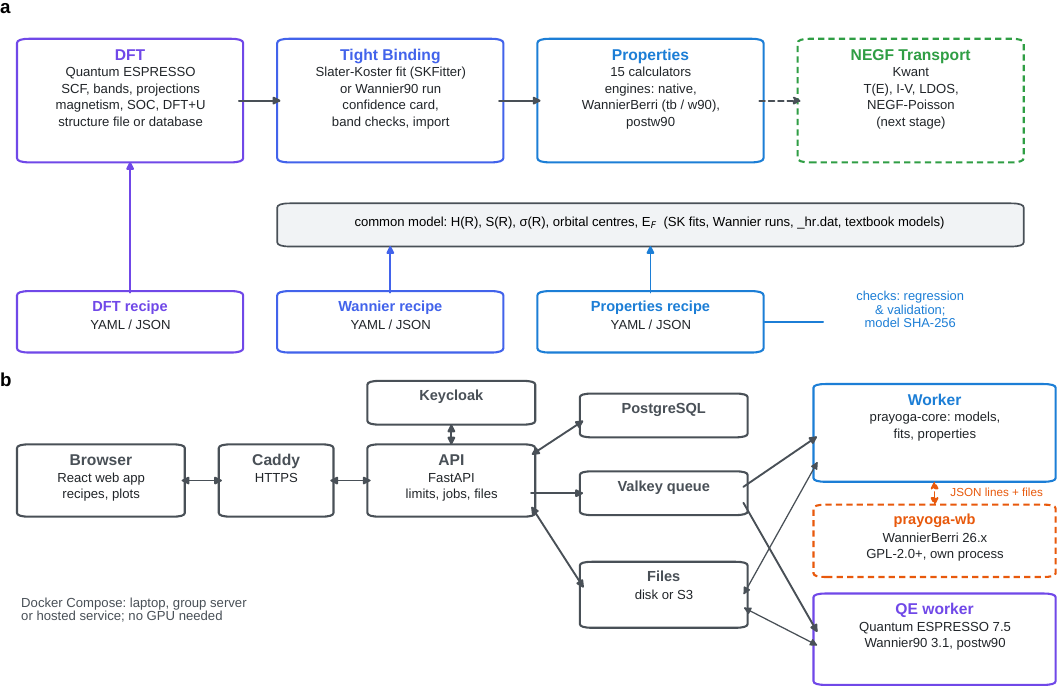}
\caption{\textbf{PRAYOGA's modules and architecture.} a, The workflow: DFT (Quantum ESPRESSO) → Tight Binding (Slater–Koster fit with SKFitter, or Wannier90) → Properties (native, WannierBerri and postw90 engines) → NEGF Transport (Kwant; next stage), with the three recipe files that reproduce each stage. b, The deployment: browser, Caddy, API, Keycloak, PostgreSQL, Valkey, Celery workers (general and Quantum ESPRESSO), and the WannierBerri program \texttt{prayoga-\allowbreak{}wb} as a separate process. Script: \texttt{scripts/\allowbreak{}fig1\_\allowbreak{}architecture.\allowbreak{}py}.}\label{fig1}
\end{figure}

PRAYOGA is organised as four modules that follow the physics: DFT, Tight Binding, Properties and NEGF Transport (Fig.~\ref{fig1}a; the deployment is in Fig.~\ref{fig1}b and Methods). Each module's results can be handed to the next with one action: a finished DFT run becomes the input of a Slater–Koster fit or a Wannier run, a fit or a Wannier model becomes a Properties project. Every module offers the same three ways in: a guided set-up in the browser, a recipe file, and a library of illustrative projects that can be opened as the user's own copy.

Each calculation is a job with live progress, a cancel action and a time limit. A cancelled fit keeps the best parameters found so far; a WannierBerri run can be stopped at any point because it runs in its own process (Sec.~\ref{sec:methods}). Inputs that the chosen engine does not use are left out of the record, so a result never claims a setting that had no effect.

The modules share one tight-binding model format (\texttt{prayoga\_\allowbreak{}tb}). A model holds the lattice, the orbital centres, the hopping matrices H(R), optionally an overlap S(R) for non-orthogonal Slater–Koster models and the spin matrices σ(R) of spinor Wannier functions, and the Fermi energy of the DFT run it came from. Slater–Koster fits, Wannier90 runs, uploaded \texttt{\_\allowbreak{}hr.\allowbreak{}dat} files and built-in textbook models (Haldane, Kane–Mele, graphene with fields, a three-band MoS₂ model~\cite{Haldane1988,KaneMele2005}) all become this format, and model modifiers act on it (below). Every calculator and engine therefore accepts every model, and the conventions (energies relative to $E_{\mathrm{F}}$, k in Å⁻¹, Ω in Å², Bloch phases with the orbital centres, AHC in S/cm and SHC in (ħ/e) S/cm) are written into each result.

\begin{figure}[tbp]
\centering
\includegraphics[width=\textwidth]{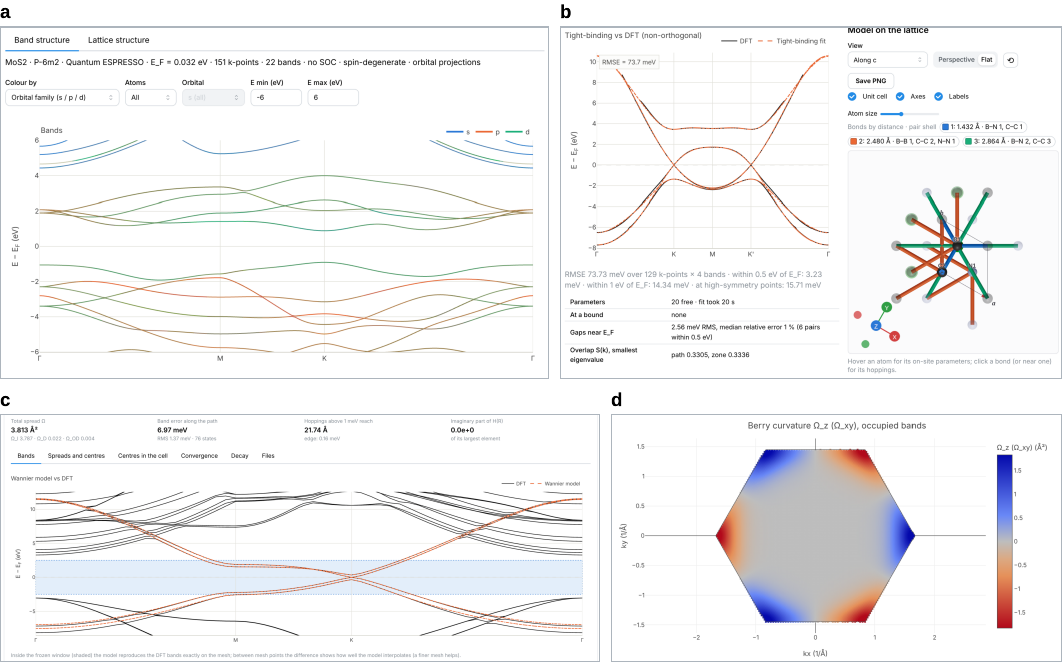}
\caption{\textbf{The platform in use.} Screenshots of the web application, taken by the repository's script \texttt{tools/\allowbreak{}screenshots/\allowbreak{}home\_\allowbreak{}screens.\allowbreak{}cjs}: a, a DFT run (MoS₂ bands coloured by orbital character); b, a Slater–Koster fit result (graphene on hBN, non-orthogonal: bands against DFT, the error summary and the model on the lattice); c, a Wannier run's band check (bilayer graphene; frozen window shaded); d, a Properties result (Berry curvature of the occupied bands of hBN over the Brillouin zone). Taken from PRAYOGA 1.0.0 (release commit be52915) on 31 Dec 2026; images in \texttt{figures/\allowbreak{}fig2\_\allowbreak{}v100/}, script \texttt{scripts/\allowbreak{}fig2\_\allowbreak{}screens.\allowbreak{}py}.}\label{fig2}
\end{figure}

\subsection{Deployment, groups and site types}\label{sec:deploy}

One code base and one set of container images serve three kinds of site, chosen by the administrator: a research site, a teaching site with classes, or both. Accounts are held in Keycloak and, where the administrator requires it, wait for approval. Users belong to one or more groups (an institute, a lab or a department); a group has its own administrators, who approve its members, appoint its teachers and set its users' resource plans within a ceiling set by the site administrator, and see only their own group's users, classes and logs. Resource plans limit storage, jobs per day, running jobs and CPU-hours per month, and every job is checked against them before it is queued. A test walks every API route as a member of one group against the data of another and requires each to be refused.

Backups, restoring onto empty targets and upgrades are scripted, and an upgrade check compares what every user can reach before and after a database migration; the live service at \url{https://prayoga-qp.in} was upgraded this way through 21 migrations in one step.

\subsection{DFT runs: relaxation, continued SCF and phonons}\label{sec:dft}

The DFT module runs Quantum ESPRESSO~\cite{Giannozzi2009,Giannozzi2017} from a DFT recipe (Sec.~\ref{sec:recipes}): the SCF, the bands along a path, the orbital projections and the density of states, and three further kinds of run that the later stages and the phonons depend on.

\textbf{Relaxation.} A recipe can relax the atoms (\texttt{relax}) or the atoms and the cell (\texttt{vc-relax}), with fixed atoms and constraints on the cell. A ``phonon-grade'' preset tightens the SCF to $10^{-12}$\,Ry and the force and stress thresholds, since phonons computed at a structure that is not at its minimum show soft or imaginary modes. The result shows the cell before and after; ``relax again from here'' loads the relaxed structure with the same settings, and the relaxed recipe can be downloaded and run elsewhere.

\textbf{Continued SCF.} A finished run can keep its charge density, and a later run can start from it. The platform allows this only when the change cannot alter the ground state it starts from: the convergence threshold, the mixing, the number of bands, the SCF k-mesh and the request for forces and stress may change, the structure, pseudopotentials, cut-offs, spin, Hubbard terms and occupations may not, and a refused continuation names the setting that differs. Tightening silicon's SCF from $10^{-9}$ to $10^{-12}$\,Ry from the kept density converged in 3 iterations, against 10 from scratch (v1.0.0rc2; the from-scratch count varies by one between runs).

\textbf{Phonons.} One \texttt{phonons} block in the DFT recipe selects one of two methods; both write the same result file and are shown in the same views (dispersion and density of states with a choice of cm$^{-1}$, THz or meV, the $\Gamma$ modes, the high-frequency dielectric tensor $\varepsilon_\infty$ and the Born effective charges $Z^*$).

\emph{Density functional perturbation theory (DFPT)}~\cite{Baroni2001} runs \texttt{ph.x} on a q-mesh, \texttt{q2r.x} for the interatomic force constants and \texttt{matdyn.x} for the dispersion and the density of states; for an insulator \texttt{ph.x} also gives $\varepsilon_\infty$ and $Z^*$, from which the non-analytic term gives the splitting of longitudinal and transverse optical (LO and TO) modes at $\Gamma$~\cite{GonzeLee1997}. The acoustic sum rule is applied, and the frequencies before it are kept beside the result. Long runs are split into parts by q-points, in the order in which \texttt{ph.x} itself visits them; each part restarts from the kept charge density, so no wavefunction checkpoint has to be stored between jobs.

\emph{Finite displacements} cover what \texttt{ph.x} does not, such as DFT+U+V and other functionals and projectors without linear-response support. phonopy~\cite{Togo2023} generates the symmetry-distinct displaced supercells, with the magnetic moments passed so that a magnetic order keeps its symmetry; each displaced supercell is an SCF with forces, with the k-mesh scaled to keep the k-point density and the convergence threshold scaled with the number of atoms; symfc~\cite{SekoTogo2024} fits the force constants. The supercell is chosen automatically as the smallest with at least 10\,Å between an atom and its periodic images, and, among supercells with at most 25\% more atoms, one whose q-grid contains the labelled points of the band path; the reason for this rule is shown in Sec.~\ref{sec:phpit}. The LO--TO term uses $\varepsilon_\infty$ and $Z^*$ from a DFPT run at $\Gamma$ when the material allows one, values given in the recipe, or is left out with a warning.

Before a phonon run is accepted, the Check estimates its time and memory and chooses the queue or refuses the run with the limit it exceeds. For DFPT the time is a sum over the irreducible q-points of the number of k-points \texttt{ph.x} uses at each q times the number of modes, with one constant calibrated on silicon; it agrees with the measured time of each q-point of a Si run within about 25\%. Spin-polarised runs with a moment of 2\,$\mu_\mathrm{B}$ or more per magnetic atom take about 1.75 times longer per mode (bcc Fe), while Ni (0.75\,$\mu_\mathrm{B}$) and Co (1.84\,$\mu_\mathrm{B}$) do not, so the factor is applied only above that moment, or when the moment is not yet known. For finite displacements the estimate is the number of displaced supercells times the cost of one supercell SCF, with factors for the memory and time of ultrasoft, PAW and norm-conserving pseudopotentials calibrated on Si and MgO. Over the six phonon runs of Table~\ref{tabph} (four DFPT, two finite-displacement; v1.0.0rc2) the Check's time was within 16\% of each run and within 2\% in total (101 against 99 minutes), and for the two 64-atom supercells its memory estimate was 1.05 times pw.x's own (4.40 against 4.18\,GB for Si, 2.03 against 1.94\,GB for MgO).

\subsection{Tight-binding models: Slater–Koster fits and Wannier functions}

PRAYOGA offers two ways to a tight-binding model, both ending in the same format: a Slater–Koster fit gives a small, transferable model whose parameters have a chemical meaning; a Wannier model reproduces the DFT bands in a window to within a few meV and carries the position and spin matrices that some Berry-phase terms need.

\textbf{Slater–Koster fits.} The Tight Binding module runs SKFitter~\cite{SKFitter}, which is developed and published as a separate code; PRAYOGA provides its set-up, runs and checks in the browser. The DFT bands and orbital projections come from a PRAYOGA DFT run or from uploaded Quantum ESPRESSO or VASP files~\cite{KresseFurthmuller1996}. The user chooses the orbitals per element, spin–orbit coupling, exchange splitting per magnetic site class, orthogonal or non-orthogonal models and the neighbour shells. In the set-up, starting values can come from published parameter sets~\cite{Elstner1998,Hourahine2020,Kotochigova1997,Harrison1980}, which the platform keeps and an administrator can update. A confidence card grades the fit before its properties are used (band error at unseen k-points, gaps near $E_{\mathrm{F}}$, orbital character, missing orbital weight, overlap conditioning), and a red or amber grade is shown again where the model enters Properties. Fourteen illustrative fits carry reference reports; their band errors range from 19.0 meV (hBN, two $p_{z}$ orbitals) to 199.8 meV (iron with spin–orbit coupling) over the fitted window (Table~\ref{tabS1} in Appendix~\ref{app:supp}).

A fit can be exported as Wannier90 files (\texttt{\_\allowbreak{}hr.\allowbreak{}dat}, \texttt{\_\allowbreak{}tb.\allowbreak{}dat}, \texttt{\_\allowbreak{}centres.\allowbreak{}xyz}) for other codes. An orthogonal model's H(R) is written exactly. For a non-orthogonal model the Löwdin-orthogonalised Hamiltonian~\cite{Lowdin1950} is sampled on a k-mesh, which the export raises until the bands within 1 eV of $E_{\mathrm{F}}$ agree with the fit to a tolerance (default 1 meV). For monolayer hBN the automatic mesh is 12 × 12 × 1 and the bands near $E_{\mathrm{F}}$ agree to 0.027 meV.

\textbf{Wannier functions.} The Wannier module runs Wannier90~\cite{Pizzi2020} in three ways: the whole sequence from a Quantum ESPRESSO recipe (Sec.~\ref{sec:methods}), from user-supplied \texttt{.\allowbreak{}win}, \texttt{.\allowbreak{}amn}, \texttt{.\allowbreak{}mmn} and \texttt{.\allowbreak{}eig} files, or from a finished \texttt{\_\allowbreak{}hr.\allowbreak{}dat}. Projections are given per element (orbitals or hybrids), as Wannier90 projection lines, or by the SCDM method~\cite{Damle2015,Vitale2020}. Before a run the recipe is checked against the DFT bands: the outer window must hold at least \texttt{num\_\allowbreak{}wann} bands and the frozen window at most \texttt{num\_\allowbreak{}wann} at every k-point, and a frozen window that leaves out $E_{\mathrm{F}}$ or ends within 20 meV of a band gives a warning. After the run a quality report gives the spreads, the convergence and the band error inside the frozen window. Spinor runs keep σ(R) from the \texttt{.\allowbreak{}spn} file, and a run can keep its postw90 files (\texttt{.\allowbreak{}chk}, \texttt{.\allowbreak{}eig}, \texttt{.\allowbreak{}mmn}, \texttt{.\allowbreak{}nnkp}, \texttt{.\allowbreak{}spn}) for the engines that need the full position and spin-current matrices.

A Wannier run made on another machine can be imported as one zip file. The importer checks the structure against the run's own recipe and the band energies of the model against those of the \texttt{.\allowbreak{}chk} and \texttt{.\allowbreak{}eig}, refuses a structural mismatch, accepts band differences up to 1 meV, and flags those up to 50 meV in every later result. On the illustrative silicon, copper, GaAs, graphene and bilayer-graphene runs the differences are 0.027–0.051 meV.

\subsection{Model modifiers}

A model can be changed without refitting it. A modified model is stored as the unchanged base model plus a list of modifiers, applied again whenever it is read. The modifiers are a spinful basis; on-site shifts of chosen elements, sites or orbitals (opposite shifts give a sublattice mass); a magnetic field, as the spin Zeeman term and, for Slater–Koster models, the orbital term $\mu_{\mathrm{B}}$ L·B; an exchange field Δ n·σ, the energy scale of a magnetic proximity effect; nearest-neighbour Rashba coupling $i\lambda_\mathrm{R}(\boldsymbol{\sigma}\times\hat{\mathbf{d}})_z$~\cite{KaneMele2005}; on-site spin–orbit coupling λ L·S for a model made without it; a uniform electric field across a non-periodic direction; and a scissor shift of the conduction bands, with its interpolation error recorded. Every calculator and engine accepts a modified model. In graphene, $\lambda_{\mathrm{R}}$ = 0.1 eV and Δ = 0.2 eV open a gap of 0.23–0.25 eV at K and K′ and give a quantum anomalous Hall insulator with C = 2 and $\sigma_{xy}$ = −2e²/h~\cite{Qiao2010}; reversing the exchange reverses C, and either term alone gives $\sigma_{xy}$ = 0.

\subsection{Properties on interchangeable engines}

The Properties module computes 15 quantities in four families (Table~\ref{tab2}): electronic (bands with orbital and spin weights, density of states, band edges, effective-mass tensors, Fermi lines, model comparison), geometric (Berry curvature, spin Berry curvature, Wilson loops, Chern numbers~\cite{Fukui2005}, anomalous and spin Hall conductivities), optical (interband Kubo conductivity) and Boltzmann (constant-relaxation-time transport, and hopping between localised states). Each calculator declares its inputs, its requirements on the model and its engines once, so the browser, the recipe files and the Python interface accept the same inputs.

Every calculator runs on the native engine, written in NumPy~\cite{Harris2020}. For an orthogonal model it uses analytic derivatives of H(k); for a non-orthogonal model, the Löwdin-orthogonalised Hamiltonian with central differences. The anomalous Hall conductivity is the Fermi-sea sum of the Berry curvature~\cite{Yao2004,Xiao2010},

\begin{gather}
\sigma_{ab} = -\frac{e^2}{\hbar}\,\frac{1}{V N_k}\sum_{n\mathbf{k}} f_{n\mathbf{k}}\,\Omega_{n,ab}(\mathbf{k}), \\
\Omega_{n,ab}(\mathbf{k}) = -2\,\mathrm{Im}\sum_{m\neq n}
\frac{\langle n|\partial_a H|m\rangle\langle m|\partial_b H|n\rangle}{(E_m-E_n)^2},
\end{gather}

with V the cell volume (vacuum included for a layer) and $N_{k}$ the number of k-points. The spin Hall conductivity uses the same sum with the conventional spin current $J^s_a = \tfrac12\{\sigma_s, \partial_a H\}$ in place of one velocity~\cite{Sinova2004,Guo2008},

\begin{gather}
\sigma^{s}_{ab} = \frac{e^2}{\hbar}\,\frac{1}{2}\,\frac{1}{V N_k}\sum_{n\mathbf{k}} f_{n\mathbf{k}}\,\Omega^{s}_{n,ab}(\mathbf{k}), \\
\Omega^{s}_{n,ab}(\mathbf{k}) = -2\,\mathrm{Im}\sum_{m\neq n}
\frac{\langle n|J^{s}_a|m\rangle\langle m|\partial_b H|n\rangle}{(E_m-E_n)^2}.
\end{gather}

For a spinor Wannier model, $\sigma_{s}$(k) is built from the model's own σ(R) with the same lattice vectors, centres and phases as H(k), so the spin current stays in one gauge; other models use the spin of their basis. Each result records which (\texttt{spin\_\allowbreak{}source}). Near-degenerate pairs are treated together below a degeneracy threshold, and an adaptive refinement adds k-points around the largest contributions. Finite temperature enters through −∂f/∂E. Boltzmann transport uses the transport distribution with a constant relaxation time τ~\cite{Pizzi2014},

\begin{gather}
\sigma_{ij}(\mu,T) = e^2 \int dE \left(-\frac{\partial f}{\partial E}\right) \Sigma_{ij}(E), \\
\Sigma_{ij}(E) = \frac{\tau}{V N_k}\sum_{n\mathbf{k}} v_{n,i}(\mathbf{k})\,v_{n,j}(\mathbf{k})\,\delta(E-E_{n\mathbf{k}}),
\end{gather}

from which the Seebeck coefficient and the electronic thermal conductivity follow as the first and second moments.

Two external engines run the same calculators where they apply (Table~\ref{tab2}). \textbf{WannierBerri}~\cite{Tsirkin2021} computes the Berry curvature, spin Berry curvature, anomalous and spin Hall conductivities by fast Fourier interpolation, on one of two routes that PRAYOGA chooses and records. On the \emph{tb} route any model is written as a Wannier90 \texttt{\_\allowbreak{}tb.\allowbreak{}dat} with diagonal position matrices and the model's σ(R), which reproduces the native calculation exactly and serves as a code check. On the \emph{w90} route WannierBerri reads the Wannier run's own \texttt{.\allowbreak{}chk}, \texttt{.\allowbreak{}eig}, \texttt{.\allowbreak{}mmn} and \texttt{.\allowbreak{}spn} and adds the full position matrices and the Qiao~\cite{Qiao2018} or Ryoo~\cite{Ryoo2019} spin current; it is the default when the run kept these files, and otherwise PRAYOGA falls back to \emph{tb} with a warning that names the approximation. \textbf{postw90}~\cite{Pizzi2020} runs on the same files for the calculators of Table~\ref{tab2}, including BoltzWann transport~\cite{Pizzi2014}; PRAYOGA reads its output into the common result format and corrects conventions where they differ (postw90 writes −Ω for the Berry curvature along a path).

An engine can be compared with another on the same model inside one calculation (\texttt{wb\_\allowbreak{}compare}): native against WannierBerri-\emph{tb} (a code check), WannierBerri \emph{tb} against \emph{w90} (the size of the position and spin-current terms). The second curve and the largest difference are stored with the result. Every unsymmetrised anomalous or spin Hall result also carries an automatic symmetry check against the magnetic point group of the structure (Sec.~\ref{sec:methods}).

\begin{table}[tbp]
\caption{\textbf{Calculators and engines.} Where each engine evaluates each of the 15 calculators (electronic, geometric, Boltzmann and optical, in that order): along a k-path, on a map of a k-plane, on a k-mesh, at one k-point, on Wilson loops, on a k-plane for the Chern numbers, or in real space; –, not offered. WannierBerri runs its four calculators on both the \emph{tb} and the \emph{w90} route; the external engines' spin Hall and Boltzmann calculations scan the Fermi energy (chemical potential) only. Source: \texttt{prayoga\_\allowbreak{}properties.\allowbreak{}registry()} at main a560b4d (5 Dec 2026), written by \texttt{scripts/\allowbreak{}table2\_\allowbreak{}registry.\allowbreak{}py}.}\label{tab2}
\footnotesize
\begin{tabularx}{\textwidth}{@{}llXXX@{}}
\toprule
\textbf{Family} & \textbf{Calculator} & \textbf{native} & \textbf{WannierBerri (tb / w90)} & \textbf{postw90} \\
\midrule
Electronic & Band structure & path & – & path \\
Electronic & Density of states & mesh & – & mesh \\
Electronic & Fermi lines & map & – & map \\
Electronic & Band edges and gap & mesh & – & – \\
Electronic & Effective masses & point & – & – \\
Electronic & Model comparison & path & – & – \\
Geometric & Berry curvature & path, map & path, map & path, map \\
Geometric & Spin Berry curvature & path, map & path, map & path, map \\
Geometric & Anomalous Hall conductivity & mesh & mesh & mesh \\
Geometric & Spin Hall conductivity & mesh & mesh ($E_{\mathrm{F}}$ scan) & mesh ($E_{\mathrm{F}}$ scan) \\
Geometric & Wilson loops around K and K' & loops & – & – \\
Geometric & Chern and valley Chern numbers & plane & – & – \\
Boltzmann & Boltzmann transport & mesh & – & mesh (μ scan) \\
Boltzmann & Hopping transport & real space & – & – \\
Optical & Optical conductivity & – & – & mesh \\
\bottomrule
\end{tabularx}
\end{table}

\section{Three recipe files as the unit of reproducibility}\label{sec:recipes}

\begin{figure}[tbp]
\centering
\includegraphics[width=\textwidth]{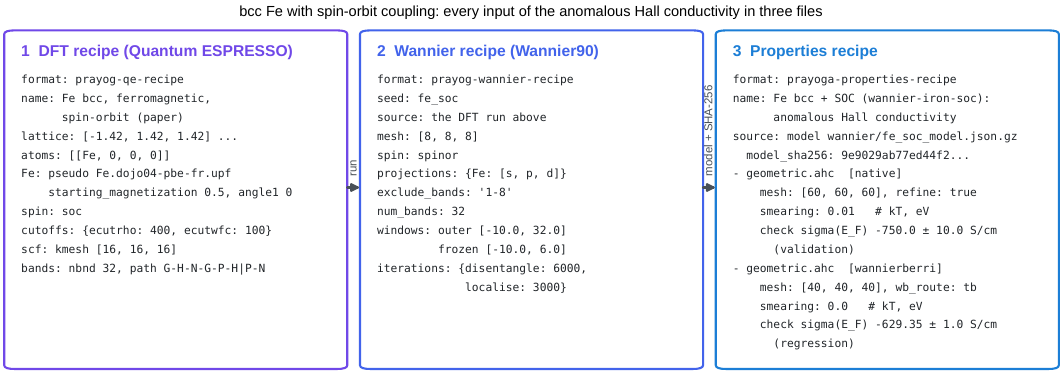}
\caption{\textbf{The three recipes of one result: bcc iron with spin–orbit coupling.} 1, the DFT recipe (bcc Fe, a = 2.84 Å, non-collinear with spin–orbit coupling, moment along z, PseudoDojo fully relativistic pseudopotential, 16³ self-consistent mesh); 2, the Wannier recipe (18 s, p, d spinor functions on an 8³ mesh, bands 1–8 excluded, frozen window up to $E_{\mathrm{F}}$ + 6 eV); 3, the Properties recipe "Fe bcc + SOC (wannier-iron-soc): anomalous Hall conductivity", which names the model by its SHA-256 hash and holds two anomalous Hall calculations: on the native engine (60³ mesh, three levels of adaptive refinement, kT = 0.01 eV) $\sigma_{xy}$($E_{\mathrm{F}}$) = −749.8 S/cm, with a validation check of −750 ± 10 S/cm (Table~\ref{tab1}), and an engine check on WannierBerri's \emph{tb} route (40³ mesh, kT = 0, no refinement), −629.35 S/cm, the native engine's value on that mesh, with a regression check of ± 1 S/cm. Arrows: the DFT run is the Wannier recipe's source; the Wannier model and its hash are the Properties recipe's source. Excerpts are read from the files by \texttt{scripts/\allowbreak{}fig3\_\allowbreak{}recipes.\allowbreak{}py} (\texttt{data/\allowbreak{}fig3\_\allowbreak{}iron\_\allowbreak{}soc/\allowbreak{}}: copies of the repository's \texttt{examples/\allowbreak{}wannier/\allowbreak{}wannier-\allowbreak{}iron-\allowbreak{}soc} recipes at main 53914e9). The DFT and Wannier recipes of this example, as shipped in the repository, keep the earlier format markers \texttt{prayog-\allowbreak{}qe-\allowbreak{}recipe} and \texttt{prayog-\allowbreak{}wannier-\allowbreak{}recipe} (panels 1 and 2), which PRAYOGA v1.0 still reads; files that PRAYOGA v1.0 writes carry \texttt{prayoga-\allowbreak{}*} markers.}\label{fig3}
\end{figure}

A PRAYOGA result is reproducible from three small text files, one per stage; Fig.~\ref{fig3} shows them for the anomalous Hall conductivity of bcc iron with spin–orbit coupling. Each is plain YAML or JSON with a format name and version, each can be written by hand, checked, run, and exported from a finished project, and none names a file or folder on the server, so a recipe moves between installations unchanged.

\textbf{The DFT recipe} describes a material and how to calculate it: the lattice and atomic positions, the species with their masses and pseudopotentials (named in the platform's SSSP~\cite{Prandini2018} or PseudoDojo~\cite{vanSetten2018} libraries), spin (none, collinear with moments per atom, or non-collinear with spin–orbit coupling), DFT+U~\cite{Dudarev1998}, cut-offs, occupations, the self-consistent k-mesh and the band path. A recipe can be started from a structure file (CIF, POSCAR, XSF) or a database entry (COD, OPTIMADE providers, the Materials Project)~\cite{Ong2013}, and is checked before it runs.

\textbf{The Wannier recipe} names its DFT source (a DFT recipe, a finished run, or uploaded files), the mesh, the spin treatment, the projections, \texttt{num\_\allowbreak{}wann} and \texttt{num\_\allowbreak{}bands}, excluded bands, the outer and frozen windows (or projectability limits, or SCDM parameters), and whether to keep the postw90 files.

\textbf{The Properties recipe} lists the property calculations of one model in order. Each entry gives the calculator, the engine and the inputs; an exported recipe is \emph{normalised}, with every input the chosen engine uses written out, so that a later change of a default cannot change its meaning. A recipe exported from a project names its model and stores the model's SHA-256, computed on the parsed JSON with sorted keys so that layout and line endings do not count; run on a different model, it warns. A hand-written recipe carries the hash only if it is added, and a textbook model is named by its parameters. An entry can carry checks:

{\footnotesize
\begin{verbatim}
- calculator: geometric.ahc
  engine: native
  inputs: {mesh: [40, 40, 40], refine: true,
           energies: {min: -2.0, max: 2.0, n: 201}}
  check:
  - {quantity: sigma, at: {efermi: 0.0}, value: -629.3, rel: 0.05,
     kind: regression, source: 'PRAYOGA slow example tests'}
\end{verbatim}
}

A check is either a \emph{regression} check (the code's own earlier number) or a \emph{validation} check (a number from outside: another engine, another code, a paper or an experiment), and a validation check must name its source. Running a recipe reports each check with the value obtained and whether it passed; the command-line runner exits with an error when one fails. The validation checks of the recipes in the paper's data set are the rows of Table~\ref{tab1}.

Every illustrative Properties project ships its recipe, and a test runs them and requires every check to pass.

Two checks show that the recipes and the result records carry everything a result depends on. A collinear NiO Wannier run (18 functions per spin) exported from one installation and imported into another gave BoltzWann conductivities and Seebeck coefficients identical to the original run at every chemical potential and temperature (σ = 4,479,121.58 S/m at μ = −2.5 eV and 300 K, zero difference), with the same model hash (check of 21 Nov 2026). A 128-function spinor Wannier run of EuMn₂Bi₂ (2.4 GB of run and postw90 files), exported and imported through the server folder and run from its Properties recipe (v1.0.0rc2, 23 Dec 2026), gave $\sigma_{yz}$ identical to the run before export at all 301 energies ($-$57.111 S/cm at $E_{\mathrm{F}}$), with the same model hash and no import warning.

\section{Validation}\label{sec:validation}

\subsection{Validation across engines}

\begin{figure}[tbp]
\centering
\includegraphics[width=\textwidth]{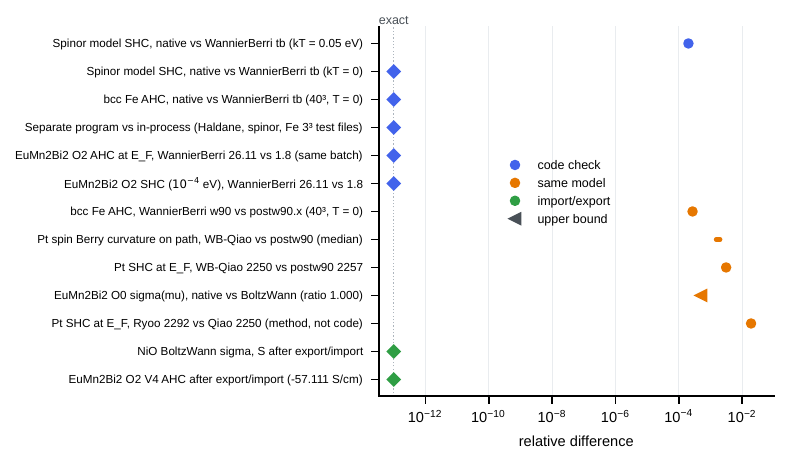}
\caption{\textbf{Agreement between engines.} Relative difference (log scale) for each comparison of Table~\ref{tab1} with a stated relative value, coloured as code checks, same model / different methods, and import/export; bars are ranges, diamonds on the left axis are exact (bit-for-bit or zero) agreement, a triangle is an upper bound. Script: \texttt{scripts/\allowbreak{}fig4\_\allowbreak{}validation.\allowbreak{}py}, data \texttt{data/\allowbreak{}table1\_\allowbreak{}validation.\allowbreak{}csv}.}\label{fig4}
\end{figure}

Where two engines evaluate the same quantity on the same model, they agree to numerical precision for code checks and to 0.4\% or better on the same Wannier model (Table~\ref{tab1}, Fig.~\ref{fig4}).

\emph{Code checks} run the same formula through two implementations. The native engine and WannierBerri's \emph{tb} route agree to 10⁻⁷ S/cm for the anomalous Hall conductivity of the Haldane model and to 10⁻¹⁰ Å² for its Berry curvature; for a spinor model with off-site σ(R) the spin Hall conductivity agrees exactly at kT = 0 and to 2 × 10⁻⁴ at kT = 0.05 eV. A Slater–Koster model from SKFitter, written out as numbers in PRAYOGA's model format, has the same H(k) and S(k) as SKFitter's own to 10⁻¹⁰ eV for every SKFitter illustrative project, also after a file round trip (10⁻⁸ eV) and on supercells. The separate WannierBerri program gives results bit for bit equal to the earlier in-process engine.

\emph{Same model, different methods} compare engines that treat the Wannier model's matrices differently. On a converged Pt model (Wannier90 tutorial 29 inputs on a 10³ mesh, 5s and 5p excluded, total spread 26.2 Å²) the k-resolved spin Berry curvature along the high-symmetry path from WannierBerri (Qiao spin current) and from postw90 agree to 0.15–0.2\% (median; correlation 0.99999), and the spin Hall conductivity $\sigma^{z}_{xy}$($E_{\mathrm{F}}$) on a 25³ mesh is 2250 (WannierBerri–Qiao, T = 0) against 2257 (ħ/e) S/cm (postw90, 10⁻⁴ eV smearing). Native and BoltzWann conductivities of the EuMn₂Bi₂ O0 Wannier model agree to a ratio of 1.000 (correlation 1.0000) and the Seebeck coefficients to 0.1–0.7 μV/K (RMS).

\emph{Model against reference} compares a model's prediction with an outside number. For bcc Fe with spin–orbit coupling and the spin polarisation along +z (the \texttt{wannier-\allowbreak{}iron-\allowbreak{}soc} example, 8³ Wannierisation), PRAYOGA gives $\sigma_{xy}$ = −750 ± 10 S/cm (native engine, three levels of adaptive refinement, kT = 0.01 eV; the range covers meshes from 60³ to 120³ and two refinement thresholds; for the sign see below). Its magnitude agrees with the published 750–757 S/cm~\cite{Yao2004,Wang2006,W90Tutorials}; this is agreement, not a reproduction, since tutorial 18 uses its own Wannier model. On the same model at T = 0 (40³ mesh, $E_{\mathrm{F}}$, no refinement) the native engine and WannierBerri's \emph{tb} route give the same value (−629.35 S/cm), WannierBerri's \emph{w90} route and postw90.x agree within 0.17 S/cm (−632.20 and −632.37 S/cm), and the position-matrix terms that the native engine leaves out add about −3 S/cm.

\begin{sidewaystable}
\caption{\textbf{Cross-engine and reference checks.} Values from the runs and tests cited in the last column; each is rerun on the v1.0.0 release candidates from the paper's recipes and tests, except the rows marked \emph{historical}, which compare against code that v1.0 no longer contains or files that are not on its test machine.}\label{tab1}
\scriptsize
\begin{tabularx}{\textheight}{@{}>{\raggedright}p{0.16\textheight}>{\raggedright}p{0.16\textheight}XX>{\raggedright\arraybackslash}p{0.13\textheight}@{}}
\toprule
\textbf{Model} & \textbf{Quantity} & \textbf{Engines compared} & \textbf{Agreement} & \textbf{Source} \\
\midrule
Haldane & AHC; Berry curvature & native vs WannierBerri \emph{tb} & 10⁻⁷ S/cm; 10⁻¹⁰ Å² & tests (\texttt{PROPERTIES.\allowbreak{}md}) \\
spinor model, off-site σ(R) & SHC, spin Berry curvature & native vs WannierBerri \emph{tb} & exact (kT = 0); 2 × 10⁻⁴ (kT = 0.05 eV) & tests \\
SKFitter illustrative projects (SK, random parameters) & H(k), S(k) & SKFitter vs PRAYOGA model file & 10⁻¹⁰ eV (file round trip 10⁻⁸ eV) & \texttt{test\_\allowbreak{}tb\_\allowbreak{}model} \\
Haldane, spinor, bcc Fe (WannierBerri's \texttt{Fe\_\allowbreak{}Wannier90} test files, 3³ Wannierisation; not the benchmark) & AHC, SHC, Berry curvature & separate program vs in-process & bit for bit & \texttt{test\_\allowbreak{}wb\_\allowbreak{}engine\_\allowbreak{}port}; historical (the in-process engine was removed before v1.0) \\
Pt (converged, 10³) & spin Berry curvature along path & WannierBerri–Qiao vs postw90 & 0.15–0.2\% (median) & benchmark; historical (converged Pt files not kept) \\
Pt (converged, 10³) & SHC $\sigma^{z}_{xy}$($E_{\mathrm{F}}$), 25³ & WannierBerri–Qiao vs postw90 & 2250 vs 2257 (ħ/e) S/cm (0.3\%) & benchmark; historical (converged Pt files not kept) \\
Pt (converged, 10³) & SHC $\sigma^{z}_{xy}$($E_{\mathrm{F}}$) & Ryoo vs Qiao & 2292 vs 2250 (1.9\%) & benchmark; historical (converged Pt files not kept) \\
EuMn₂Bi₂ O0 (Wannier, 128 functions) & σ, Seebeck vs μ & native vs BoltzWann & ratio 1.000; 0.1–0.7 μV/K & EuMn₂Bi₂ runs \\
EuMn₂Bi₂ O0 & SHC tensor vs E & WannierBerri \emph{w90} vs native \emph{tb} & correlation 0.991–1.000 & EuMn₂Bi₂ runs \\
bcc Fe (Wannier, QE) & AHC sign & PRAYOGA vs Wannier90 tutorial 18 & consistent (−z → +, +z → −) & issue 36 \\
bcc Fe (Wannier, QE) & AHC size & native, 3-level refinement, kT = 0.01 eV, 60³–120³; vs published & −750 ± 10 S/cm; published 750–757 S/cm in magnitude & issue 37 (30 Nov) \\
bcc Fe (Wannier, QE) & AHC $\sigma_{xy}$($E_{\mathrm{F}}$), T = 0, 40³, unrefined & native vs WannierBerri \emph{tb}; WannierBerri \emph{w90} vs postw90.x & identical (−629.35 S/cm); 0.17 S/cm (−632.20 vs −632.37) & issue 37 (30 Nov) \\
EuMn₂Bi₂ O2 (V4) & AHC $\sigma_{yz}$($E_{\mathrm{F}}$) & export/import, same engine & identical at all 301 energies (−57.111 S/cm at $E_{\mathrm{F}}$) & O2 V4 import check, v1.0.0rc2, 23 Dec \\
NiO (collinear Wannier) & BoltzWann σ, S & export/import, same engine & identical & NiO import check (21 Nov); historical (the NiO Wannier run is not on the v1.0 test machine; export/import unchanged since) \\
EuMn₂Bi₂ O2 (V4) & AHC $\sigma_{yz}$($E_{\mathrm{F}}$) & WannierBerri 1.8 in-process vs 26.11 in prayoga-wb (same FFT batch) & identical at $E_{\mathrm{F}}$ (−57.1111 S/cm); ≤ 7 × 10⁻⁸ S/cm over $E_{\mathrm{F}}$ ± 1.5 eV & step 5 (26 Nov); historical (WannierBerri 1.8 is not in v1.0) \\
EuMn₂Bi₂ O0 & SHC tensor vs E & WannierBerri 1.8 vs 26.11 (reference batch not recorded) & 0.5 (ħ/e) S/cm RMS within ±0.5 eV; recipe checks pass (±1) & step 5 (26 Nov); historical (WannierBerri 1.8 is not in v1.0) \\
EuMn₂Bi₂ O2 & SHC tensor vs E (threshold 10⁻⁴ eV) & WannierBerri 1.8 in-process vs 26.11 in prayoga-wb (same FFT batch, 8 × 8 × 3) & identical & step 5 (26 Nov); historical (WannierBerri 1.8 is not in v1.0) \\
\bottomrule
\end{tabularx}
\end{sidewaystable}

\subsection{Phonons: two methods and experiment}\label{sec:phval}

\begin{figure}[tbp]
\centering
\includegraphics[width=\textwidth]{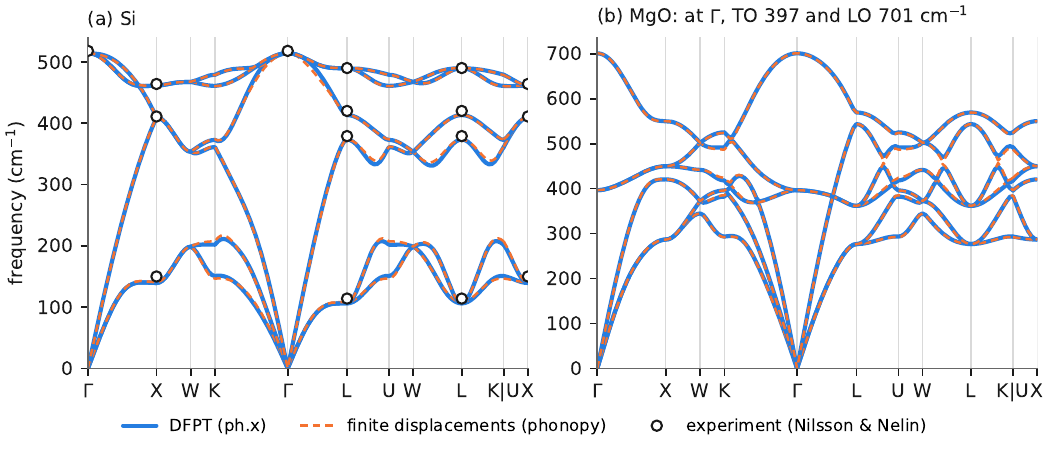}
\caption{\textbf{Phonon dispersions of Si and MgO from the two methods.} Solid: DFPT (\texttt{ph.x}, 4 × 4 × 4 q-mesh, PBE); dashed: finite displacements (phonopy and symfc, 64-atom supercells, displacement 0.01\,Å; for MgO the LO--TO term from the DFPT $\Gamma$ run); circles: neutron data for Si~\cite{NilssonNelin1972} at $\Gamma$, X and L. The two curves lie on top of each other except for differences of up to 2\,cm$^{-1}$ in the TA branches of Si. Data: \texttt{qe\_\allowbreak{}phonons.\allowbreak{}json} of the examples \texttt{dft-\allowbreak{}ph-\allowbreak{}si}, \texttt{dft-\allowbreak{}ph-\allowbreak{}mgo}, \texttt{dft-\allowbreak{}ph-\allowbreak{}si-\allowbreak{}fd} and \texttt{dft-\allowbreak{}ph-\allowbreak{}mgo-\allowbreak{}fd}; script \texttt{scripts/\allowbreak{}fig\_\allowbreak{}phonons.\allowbreak{}py}. Runs on v1.0.0rc2, 23 Dec 2026.}\label{figph}
\end{figure}

The phonon examples check each method against neutron and optical data and the two methods against each other (Table~\ref{tabph}, Fig.~\ref{figph}). Each is an illustrative project whose DFT recipe carries the experimental values as validation checks, within the larger of 15\,cm$^{-1}$ and 8\%, and its own earlier values as regression checks.

With DFPT on a 4 × 4 × 4 q-mesh, silicon's frequencies at $\Gamma$, X and L lie within 11\,cm$^{-1}$ (7\%) of the neutron data of Nilsson and Nelin~\cite{NilssonNelin1972}, the largest difference being the transverse acoustic (TA) modes, which PBE places slightly low. Its $\varepsilon_\infty$ of 14.0 is above the measured 11.9; semilocal functionals overestimate $\varepsilon_\infty$ because of the band-gap error~\cite{He2014}. MgO, a polar crystal, gives TO and LO frequencies at $\Gamma$ of 396.5 and 701.1\,cm$^{-1}$, against about 400\,cm$^{-1}$ measured for TO~\cite{He2014}. The LO branch lies 4--5\% below the neutron data of Sangster et al.\ within 0.1\,(2$\pi$/$a$) of $\Gamma$ along [111], and within 1.5\% from 0.2 to 0.4\,(2$\pi$/$a$) and at X~\cite{Sangster1970}; $\varepsilon_\infty$ = 3.12 against the measured 2.96~\cite{Sangster1970}, and $Z^*$(Mg) = 1.96 against 1.95--1.99 derived from the measured LO--TO splitting and $\varepsilon_\infty$ (not an independent measurement). For ferromagnetic bcc Fe the H point and the upper N branches agree with Minkiewicz et al.~\cite{Minkiewicz1967}, while the lowest N branch (175 against 150\,cm$^{-1}$) and P (233 against 212\,cm$^{-1}$) lie outside; these modes are known to be hard for every common functional, and the example records them as references rather than validated values. Ni agrees with Birgeneau et al.~\cite{Birgeneau1964} at X and L within 6.1\,cm$^{-1}$.

The two methods agree closely when the supercell is chosen as described in Sec.~\ref{sec:dft}. For silicon on a 64-atom supercell (the conventional cell doubled in each direction), finite displacements give the X and L TA modes at 140.8 and 108.0\,cm$^{-1}$ against 139.4 and 106.1 from DFPT, and every other mode at $\Gamma$, X and L within 0.5\,cm$^{-1}$; for MgO on a 64-atom supercell with the LO--TO term from DFPT, $\Gamma$ TO and LO are 396.7 and 701.2\,cm$^{-1}$ against 396.5 and 701.1. Both methods give the same $\varepsilon_\infty$ and $Z^*$ because the finite-displacement runs take them from the DFPT $\Gamma$ calculation.

\begin{table}[tbp]
\caption{\textbf{Phonon checks.} Frequencies in cm$^{-1}$ at the labelled points (modes in order of frequency). DFPT on a 4 × 4 × 4 q-mesh (Ni 2 × 2 × 2), finite displacements (FD) on 64-atom supercells. Experiment: Si~\cite{NilssonNelin1972}; Fe~\cite{Minkiewicz1967}; Ni~\cite{Birgeneau1964} (Table I, 296 K); MgO: LO and $\varepsilon_\infty$~\cite{Sangster1970} (neutron LO along [111], q in units of 2$\pi$/$a$; no point at $\Gamma$), TO~\cite{He2014}, $Z^*$(Mg) derived from the measured LO--TO splitting and $\varepsilon_\infty$. Runs on v1.0.0rc2, 23 Dec 2026.}\label{tabph}
\footnotesize
\begin{tabularx}{\textwidth}{@{}llXX@{}}
\toprule
\textbf{Material} & \textbf{Quantity} & \textbf{Compared} & \textbf{Values} \\
\midrule
Si & $\Gamma$ optical & DFPT vs experiment & 514.1 vs 518 \\
Si & X (TA, LA/LO, TO) & DFPT vs experiment & 139.4, 409.5, 461.2 vs 150, 411, 464 \\
Si & L (TA, LA, LO, TO) & DFPT vs experiment & 106.1, 373.4, 413.3, 489.8 vs 114, 379, 420, 490 \\
Si & $\varepsilon_\infty$ & DFPT vs experiment & 14.03 vs 11.9 \\
Si & X and L TA & FD vs DFPT & 140.8, 108.0 vs 139.4, 106.1 \\
Si & other modes at $\Gamma$, X, L & FD vs DFPT & within 0.5 \\
MgO & $\Gamma$ TO & DFPT vs experiment & 396.5 vs $\approx$400 \\
MgO & LO along [111], q = 0.1; 0.4 & DFPT vs experiment & 696.0 vs 724.8 ± 8.3; 615.3 vs 613.8 \\
MgO & X LO & DFPT vs experiment & 550.2 vs 554.0 \\
MgO & $\varepsilon_\infty$; $Z^*$(Mg) & DFPT vs experiment; derived & 3.12 vs 2.96; 1.96 vs 1.95--1.99 \\
MgO & $\Gamma$ TO, LO; X & FD vs DFPT & 396.7, 701.2 vs 396.5, 701.1; 550.1 vs 550.2 \\
Fe & H; N (three modes); P & DFPT vs experiment & 286.9 vs 285.2; 174.6, 210.9, 295.4 vs 150.1, 213.5, 306.9; 233.3 vs 211.8 \\
Ni & X (TA, LA); L (TA, LA) & DFPT vs experiment & 210.9, 282.7 vs 209.1, 285.2; 147.5, 291.0 vs 141.4, 296.2 \\
\bottomrule
\end{tabularx}
\end{table}

\subsection{What cross-checking showed about the methods and the material}

\begin{figure}[tbp]
\centering
\includegraphics[width=0.49\textwidth]{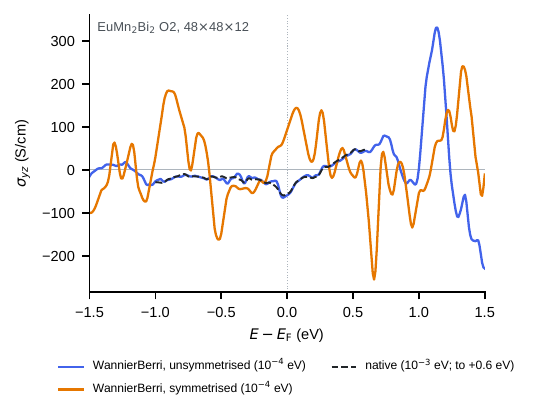}\hfill\includegraphics[width=0.49\textwidth]{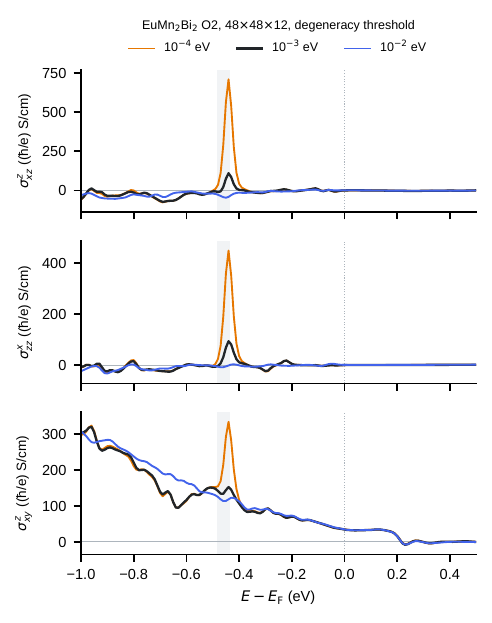}
\caption{\textbf{What cross-checking showed in EuMn₂Bi₂.} a, O2: $\sigma_{yz}$(E) unsymmetrised and symmetrised (both 48 × 48 × 12 k-mesh, degeneracy threshold 10⁻⁴ eV) and native (10⁻³ eV; −1 to +0.6 eV). b, O2 spin Hall components vs E for degeneracy thresholds 10⁻⁴, 10⁻³ and 10⁻² eV (WannierBerri 26.11, 48 × 48 × 12 k-mesh, FFT batch 8 × 8 × 3, three refinement levels; shaded: −0.48 to −0.44 eV). The −0.44 eV feature breaks the $m_{x}$ mirror of O2 and is an artefact of the degeneracy threshold, present with or without refinement. Scripts: \texttt{scripts/\allowbreak{}fig5a\_\allowbreak{}eumn2bi2\_\allowbreak{}sym.\allowbreak{}py} (a), \texttt{scripts/\allowbreak{}fig5b\_\allowbreak{}eumn2bi2\_\allowbreak{}degen.\allowbreak{}py} (b).}\label{fig5}
\end{figure}

Running several engines on the same model shows which choices of method change a result and by how much; a single engine makes these choices without showing their effect. We list them with the size of each effect, for the methods and for EuMn₂Bi₂ (Fig.~\ref{fig5}).

\textbf{Position terms.} The \emph{tb} route treats each Wannier function as a point at its centre; the \emph{w90} route adds the full Berry-connection and spin-current matrices, which need the Wannier run's \texttt{.\allowbreak{}chk}, \texttt{.\allowbreak{}eig}, \texttt{.\allowbreak{}mmn} and \texttt{.\allowbreak{}spn} (and, for WannierBerri, the \texttt{.\allowbreak{}nnkp}). In EuMn₂Bi₂ these terms change the spin Hall conductivity by 10–25\% at charge neutrality and by 5–10\% when doped, so for a real material the \emph{tb} route serves as a code check.

\textbf{Spin-current definition.} The spin Hall conductivity depends on how the spin current is built from the Wannier matrices: Qiao's scheme~\cite{Qiao2018} approximates the product of spin and velocity, Ryoo's~\cite{Ryoo2019} evaluates it in full. On the same Pt model and mesh the two give 2250 and 2292 (ħ/e) S/cm, a difference of about 2\% (Table~\ref{tab1}); each result records the scheme used.

\textbf{Symmetrisation in a low-symmetry magnetic order.} Symmetrising a Wannier model's real-space matrices with the crystal's magnetic group~\cite{Tsirkin2021,Iraola2022} removes symmetry-breaking noise left by the Wannierisation. In the EuMn₂Bi₂ order with ferromagnetic Eu layers (O2) the magnetic group has only two operations, none combined with time reversal, so symmetrisation constrains little and yet changes the answer: $\sigma_{yz}$($E_{\mathrm{F}}$) was +93.4 S/cm symmetrised (computed with a pre-release PRAYOGA version that used irrep) and −59.0 S/cm unsymmetrised (both on a 48 × 48 × 12 k-mesh with a degeneracy threshold of 10⁻⁴ eV), and the unsymmetrised curve follows the native engine, which uses no symmetry (correlation 0.98 over energy; Fig.~\ref{fig5}a). Symmetrised spin-current matrices likewise gave, for the O0 order on a 48 × 48 × 12 mesh, a spin Hall tensor that no longer matched the native one (correlation −0.3 for $\sigma^{z}_{xy}$, against 0.990–0.999 for every non-zero component unsymmetrised on the same mesh). We therefore report unsymmetrised results; PRAYOGA v1.0 does not symmetrise (Sec.~\ref{sec:methods}).

\textbf{Degeneracy thresholds.} Kubo sums treat bands closer than a threshold as degenerate. In EuMn₂Bi₂ the P·T-paired bands of the antiferromagnetic orders are split by up to a few meV in an unsymmetrised run and need a threshold near 0.01 eV. In O2 the bands are not paired. On one 48 × 48 × 12 mesh, a threshold of 10⁻⁴ eV gives a spike at −0.44 eV ($\sigma^{z}_{xz}$ = 708, $\sigma^{x}_{zz}$ = 450 (ħ/e) S/cm) that shrinks to 110 and 94 at 10⁻³ eV and changes sign at 10⁻² eV (−41 and −0.6) (Fig.~\ref{fig5}b), while at $E_{\mathrm{F}}$ the components change by at most 5 across the three thresholds and at charge neutrality by at most 7 ($\sigma^{z}_{yx}$). Across all six O2 runs (three thresholds, with and without refinement) the reported $\sigma^{z}_{xy}$ is 33.76–34.08 (ħ/e) S/cm at $E_{\mathrm{F}}$ and 30.97–31.41 at +0.16 eV, within 1.5\%. The largest effect is the spike at −0.44 eV, and it is an artefact of the degeneracy threshold (near-degenerate band pairs on the 48 × 48 × 12 mesh), present with or without refinement, not physics: the magnetic point group of O2 is m (mirror $m_{x}$, no time reversal), which allows only the 13 components with an odd number of x indices, and at −0.44 eV the forbidden $\sigma^{z}_{zz}$ reaches 453 (ħ/e) S/cm at 10⁻⁴ eV and −169 at 10⁻³ eV, while at 10⁻² eV no forbidden component near the feature exceeds 13 (12.9 at −0.45 eV). In O2 the bands are not paired, so splittings of a few meV are real: 10⁻² eV treats them as degenerate and drops genuine contributions ($\sigma^{z}_{xy}$ between −1.0 and −0.5 eV is visibly smoothed in Fig.~\ref{fig5}b; on the hole side the components move from their 10⁻³ eV values by a median of about 40 (ħ/e) S/cm and up to 160), while 10⁻⁴ eV lets near-degenerate k-points blow up (the spike). We report O2 at 10⁻³ eV: it removes the spike and agrees with 10⁻⁴ eV to within 28 (ħ/e) S/cm (median 2) from −0.26 to +0.79 eV, and on the rest of the hole side (−1.0 to −0.1 eV, outside the spike) the allowed components of the 10⁻³ and 10⁻⁴ eV runs differ by at most 55 (at −0.52 eV); the largest difference there, 138 (ħ/e) S/cm at −0.31 eV, is in the forbidden $\sigma^{z}_{zz}$ of the 10⁻³ eV run. It comes from a single k-point of the 48 × 48 × 12 mesh that lies on the $m_{x}$ mirror plane, where two bands are accidentally degenerate to 0.16 meV about 12 meV above −0.31 eV; by symmetry its contribution must vanish. The adaptive refinement removes this point at 10⁻⁴ and 10⁻² eV but did not select it at 10⁻³ eV. The allowed components receive less than 3 (ħ/e) S/cm from it. More than 0.05 eV from these two features, the forbidden components between −1.0 and +0.8 eV stay below 45, 30 and 6 (ħ/e) S/cm at 10⁻⁴, 10⁻³ and 10⁻² eV. The 10⁻² eV run respects the mirror best but loses genuine terms: its allowed components differ from the 10⁻³ eV run by up to 79 on the hole side (−0.64 eV) and 164 at +0.75 eV, where $\sigma^{z}_{yx}$ is 206 and 204 at 10⁻³ and 10⁻⁴ eV but 42 at 10⁻² eV; these differences are the same without refinement, and 10⁻³ and 10⁻⁴ eV agree there; a mirror test cannot detect such a symmetric loss of near-degenerate interband terms. PRAYOGA records the threshold with every result, so a spike can be traced to it. Artefacts of this kind show up in components that the symmetry forbids, so PRAYOGA now checks every unsymmetrised anomalous and spin Hall result against the magnetic point group (Sec.~\ref{sec:methods}); the check flags the O2 run at 10⁻³ eV.

\textbf{Mesh, FFT batches and threads.} The first O1 and O2 spin Hall runs silently ran on a 52 × 52 × 10 mesh instead of the 48 × 48 × 12 asked, because WannierBerri rounded the mesh to whole FFT batches; PRAYOGA now runs the asked mesh exactly or refuses. Moving to 48 × 48 × 12 changed O1 by at most 6 (ħ/e) S/cm on the doped rows and 8 at charge neutrality. O2 changed by 35–60 on the deep hole side (≥ 4.5 × 10²⁰ holes cm⁻³), typically 15–30\%, up to a factor of two for one small component ($\sigma^{y}_{xz}$ from −51 to −111), by 10 at neutrality and by at most 7 for light doping and on the electron side; on the deep hole side, mesh, batch and threshold interact through the adaptive refinement (for example, at 4.5 × 10²⁰ holes cm⁻³ $\sigma^{y}_{xz}$ is −51 on the old mesh, −111 on 48 × 48 × 12 at 10⁻³ eV, and −78 at 10⁻² eV): near −0.31 eV there is a sampling artefact from a single k-point on the $m_{x}$ mirror plane (see the degeneracy paragraph) that the refinement removes at 10⁻⁴ and 10⁻² eV but misses at 10⁻³ eV, yet the allowed components there agree with the clean 10⁻⁴ eV run within about 7 (ħ/e) S/cm, and the 10⁻² eV value differs through the near-degenerate terms that threshold drops (Degeneracy thresholds). With adaptive refinement the result also depends on the FFT batch layout, because refinement subdivides whole batches: O2 $\sigma_{yz}$($E_{\mathrm{F}}$) is −57.11 S/cm with 16 × 16 × 6 batches and −58.43 S/cm with 8 × 8 × 3 (48 × 48 × 12, 10⁻³ eV; RMS 2 S/cm within ±0.5 eV of $E_{\mathrm{F}}$, up to 18 S/cm at peaks). The cleanest example is O3: on the same 48 × 48 × 12 mesh, changing the batch from the one WannierBerri chose in the earlier run (not recorded; most likely 16 × 16 × 6) to 8 × 8 × 3 moved $\sigma^{z}_{xy}$ at the neutral point (+0.12 eV) from 30.1 to 34.2 (ħ/e) S/cm (about 13\%), with a whole-tensor RMS change of 1.5 (ħ/e) S/cm (0.44 within ±0.5 eV of $E_{\mathrm{F}}$); since WannierBerri 26.11 and 1.8 agree at a fixed batch (Sec.~\ref{sec:methods}), the batch alone causes this. The number of BLAS threads and the contraction path can tip near-ties in the refinement by about 1\% (Haldane anomalous Hall conductivity with three refinement levels: 95.40 S/cm on one thread, 94.57 S/cm on four). Unrefined results depend on none of these. PRAYOGA records the batch, the thread count and the contraction path with every result and can pin the batch (\texttt{wb\_\allowbreak{}fft\_\allowbreak{}batch}).

\textbf{Hot spots and refinement.} The anomalous Hall conductivity of bcc Fe does not converge on uniform meshes. Unrefined, at kT = 0.01 eV, $\sigma_{xy}$($E_{\mathrm{F}}$) goes from −635 (40³) to −706 (60³) and −885 S/cm (80³); at 80³ a grid point falls on a Berry-curvature hot spot. All three engines move together, within 3 S/cm of each other, so the mesh, not the engine, sets the error. Adaptive refinement has to find such points, and the engines refine differently. The native engine flags k-points by the Berry curvature of single bands and converges (−749.8 and −750.6 S/cm at 60³ and 80³). WannierBerri refines whole shifts of its FFT grid rather than the k-points around a hot spot, so three levels changed $\sigma_{xy}$ by 0.5–2.3 S/cm. postw90's adaptive refinement only smooths peaks that already fall on grid points and cannot find those between them (−614, −685 and −718 S/cm at 40³, 60³ and 80³). postw90.x took 8,816 s for the 80³ mesh (18,245 s with its refinement), against 3–10 min for the native engine and WannierBerri.

\textbf{Frozen-window placement.} For O2, a frozen window up to +2.0 eV gave Wannier functions with spreads up to 15 Å² and $\Omega_{\mathrm{D}}$ = 13–15 Å² after up to 10,000 disentanglement steps; lowering it to +1.0 eV gave a largest spread of 2.8 Å², $\Omega_{\mathrm{D}}$ = 0.16 Å², and a band error of 3.9 meV (RMS) in the frozen window. The Wannier recipe check now warns when the frozen top sits within 20 meV of a band.

\textbf{Sublattice assignment in a fit.} A Slater–Koster fit to band energies alone does not fix which of two atoms of the same species sits lower. For Graphene-on-hBN, refits from the same SKFitter recipe land on either carbon ordering (on-site difference $-$0.029 or +0.029\,eV) with band errors that differ by about 0.1\,meV, depending on the number of starting points and the random seed; the valley Chern number at K is $-$0.718 for the model stored with the Properties example and about +0.28 for a refit with the carbons swapped. The stored model, like the reference fit of Table~\ref{tabS1} (valley Chern number $-$0.69), follows DFT's projections (the valence state at K lies 97.6\% on the carbon above B), and PRAYOGA reproduces the example's value because its recipes carry the fitted parameters and the model's SHA-256; a fresh refit is not guaranteed to. Sublattice-sensitive quantities such as the valley Chern number and the Berry curvature therefore need the orbital projections checked, not only the band energies; a check of each sublattice's share of the states at K against the DFT projections is planned for a 1.0.x release.

\textbf{Sign conventions.} The sign of the anomalous Hall conductivity is defined only together with the direction of the spin polarisation, which Quantum ESPRESSO reports as the "magnetisation". Wannier90's tutorial 18 describes iron magnetised along ẑ, but its Quantum ESPRESSO input sets \texttt{starting\_\allowbreak{}magnetization(1) = -\allowbreak{}1}, so the spin polarisation lies along −z, and its solutions give $\sigma_{xy}$ > 0~\cite{W90Tutorials}. With the spin polarisation along +z PRAYOGA gives $\sigma_{xy}$ = −750 ± 10 S/cm; on the tutorial's own model it gives a positive value (Table~\ref{tab1}).

\subsection{Phonon pitfalls}\label{sec:phpit}

\textbf{Supercell commensurability.} A finite-displacement calculation is exact only at the q-points of its supercell's grid and interpolates in between. The first automatic choice for silicon, the primitive cell tripled in each direction (54 atoms, 11.5\,Å between images), contains neither X nor L on its grid, and its TA mode at X came out at 122.1\,cm$^{-1}$ against 139.4 from DFPT, outside any tolerance although the supercell is larger than the usual rule of thumb asks. The 64-atom conventional supercell, whose grid contains $\Gamma$, X, W and L, gives 140.8. The automatic choice now prefers such a grid, and the run's notes list which labelled points lie on it and which are interpolated.

\textbf{Acoustic sum rule at $\Gamma$.} \texttt{ph.x} gives the acoustic modes at $\Gamma$ as small non-zero values (−14.4\,cm$^{-1}$ for Si, −7.1 for Fe, +4.4 for MgO in these runs), and the raw Born charges of Si as ±0.09 instead of zero. These are numerical errors of the finite basis and integration grids, not physics; the platform reports the values after the sum rules and keeps the raw ones in the result, so a large violation, which points to an unconverged run, stays visible.

\textbf{A compile-time limit.} Quantum ESPRESSO's Hubbard input card accepts at most \texttt{natx} atoms, 50 by default, so a 64-atom DFT+U+V supercell of NiO stopped at its first step. The worker image now builds Quantum ESPRESSO with \texttt{natx} = 256 and records it, and the Check refuses a supercell beyond the limit of the installed build. That supercell then needed about 8 hours per SCF on 24 processes; DFT+U+V phonons of NiO are left to a later release.

\section{Worked example: EuMn₂Bi₂ from three recipes}\label{sec:eumn2bi2}

The magnetic Zintl compound EuMn₂Bi₂ shows the chain on a hard case: four magnetic orders (O0–O3) of a cell with two formula units, spin–orbit coupling, 128 spinor Wannier functions per order, and spin Hall, anomalous Hall and Boltzmann transport on three engines. The whole calculation is three recipe files per order.

Each order is one DFT recipe, one Wannier recipe (Eu d, f; Mn s, d; Bi s, p projections, frozen window up to +1.0 eV, postw90 files kept) and one Properties recipe. The Wannier models reproduce the DFT bands within ±0.5 eV of $E_{\mathrm{F}}$ to 1.1–3.5 meV (RMS). The Properties recipe runs the anomalous and spin Hall conductivities on WannierBerri's \emph{w90} route (Qiao spin current, 48 × 48 × 12 mesh with three levels of adaptive refinement, kT = 0.01 eV) and the Boltzmann transport on postw90, and carries its checks: the anomalous Hall conductivity must vanish by P·T symmetry in O0, O1 and O3 (validation, ±6 S/cm), and the O2 anomalous Hall and all spin Hall values at $E_{\mathrm{F}}$ and at charge neutrality must match the earlier runs (regression, ±1).

All four recipes ran on PRAYOGA v1.0.0rc1 and every check passed; the spin Hall values and the O2 anomalous Hall value were identical to the earlier runs (Table~\ref{tab3}).

\begin{table}[tbp]
\caption{\textbf{EuMn₂Bi₂ from recipes.} Per order: the Wannier band error (RMS within ±0.5 eV of $E_{\mathrm{F}}$), the checks passed, and the wall time and peak memory of each calculation: anomalous Hall (AHC) and spin Hall (SHC) conductivity on WannierBerri (\emph{w90} route, 48 × 48 × 12 mesh with three levels of refinement) and Boltzmann transport on postw90 (BoltzWann). AHC and SHC run on the Properties worker, Boltzmann on the Quantum ESPRESSO worker. Runs of 23 Dec 2026 on PRAYOGA v1.0.0rc1 (WannierBerri 26.11). All EuMn₂Bi₂ timings come from one machine: Intel Core i9-14900K (8 performance + 16 efficiency cores, 32 threads; MSI BIOS 7E13v1C of 25 Aug 2026, Intel microcode 0x137), 64 GB RAM at JEDEC DDR5-4800 (no XMP), Windows with Docker Desktop on WSL2 (56 GB and 32 processors for the VM, worker limited to 50 GB), 2 BLAS threads per WannierBerri job, and one job at a time on both workers (a Boltzmann job runs postw90 on the Quantum ESPRESSO worker with about 24 processes and could otherwise overlap a WannierBerri job on the Properties worker). Times are with the WannierBerri cache reused; building it adds 110–140 s. Because the CPU mixes performance and efficiency cores, single-job times can vary with the cores a job lands on. Earlier runs of the same recipes (26–28 Nov 2026, before the BIOS and microcode update) gave identical results, with spin Hall times within 3\% and the O0 and O2 anomalous Hall times within 4\% of these (O0 652 s, O2 1314 s). Total: the sum of the three calculations; loading the model, transferring files and waiting in the queue are not included. –: not logged.}\label{tab3}
\centering
\small
\begin{tabular}{@{}lccrrrrrrr@{}}
\toprule
 & \textbf{Band error} & \textbf{Checks} & \multicolumn{3}{c}{\textbf{Wall time (s)}} & \multicolumn{3}{c}{\textbf{Peak memory (GiB)}} & \textbf{Total} \\
\cmidrule(lr){4-6}\cmidrule(lr){7-9}
\textbf{Order} & \textbf{(meV)} & \textbf{passed} & AHC & SHC & Boltz. & AHC & SHC & Boltz. & \textbf{(min)} \\
\midrule
O0 & 1.6 & 4 / 4 & 627 & 1342 & 1222 & 5.4 & 14.3 & – & 53 \\
O1 & 1.3 & 4 / 4 & 563 & 1495 & 1221 & 6.4 & 13.3 & 27.6 & 55 \\
O2 & 3.5 & 5 / 5 & 1312 & 1430 & 1224 & 14.9 & 12.4 & 27.5 & 66 \\
O3 & 1.1 & 4 / 4 & 668 & 1608 & 1339 & 6.2 & 13.3 & 27.7 & 60 \\
\bottomrule
\end{tabular}
\end{table}

\begin{figure}[tbp]
\centering
\includegraphics[width=\textwidth]{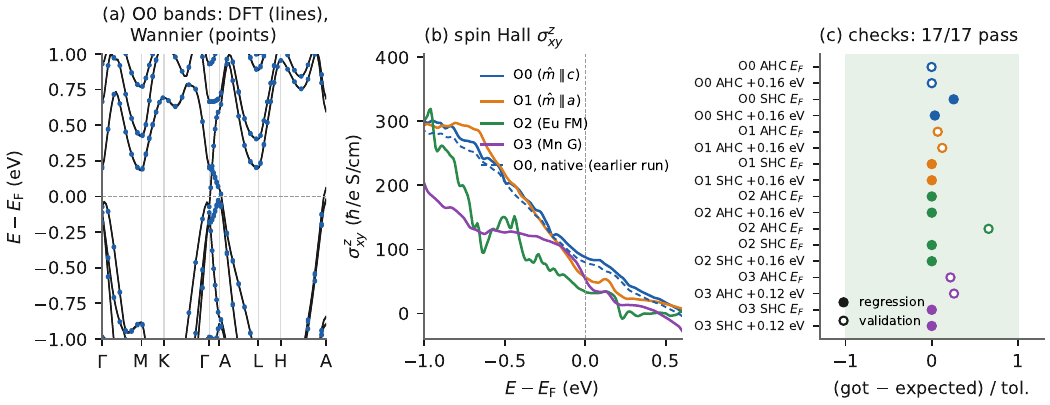}
\caption{\textbf{EuMn₂Bi₂ end to end.} a, DFT bands (lines) and the Wannier interpolation (points) of O0; b, $\sigma^{z}_{xy}$(E) of the four orders from WannierBerri (the Properties recipes' spin Hall calculations), with the native engine's curve for O0 (dashed; an earlier run on the same model, 48 × 48 × 12 mesh); c, every check of the four Properties recipes as (got $-$ expected)/tolerance: filled, regression against earlier runs (±1); open, validation (the anomalous Hall conductivity of O0, O1 and O3 is zero by P·T, ±6\,S/cm; O2 against a direct WannierBerri call, ±2\,S/cm). All 17 pass. From the v1.0.0rc1 runs of Table~\ref{tab3}; script \texttt{scripts/\allowbreak{}fig6\_\allowbreak{}eumn2bi2.\allowbreak{}py}.}\label{fig6}
\end{figure}

\section{Teaching}\label{sec:teaching}

Each module has a library of illustrative projects with a guide and ``Try this'' variations that change one setting: Quantum ESPRESSO runs including the phonon examples, fourteen Slater–Koster fits, the Wannier examples and fifteen Properties projects, from textbook models to fits of real materials. Tests check the numbers the guides quote, and a class needs no local installation. In 2026 the 17 students of EE787 Topological Electronics at IIT Bombay did two graded assignments in PRAYOGA. On graphene they made $p_{z}$ and s–p fits, computed the Berry curvature, Chern number and Wilson loops, and made a Chern insulator with the exchange and Rashba modifiers; on platinum they made a fit with spin–orbit coupling and computed its spin Hall conductivity against energy, mesh and temperature, comparing with Guo et al.~\cite{Guo2008}.

On a site with classes, a teacher creates a class in their group, enrols students and hands out assignments. An assignment gives each student their own copy of a starting project (an illustrative project stripped of its results and reference values, or a set of recipes) and a list of questions. A student answers by attaching results from their own runs, which ``Freeze \& attach'' stores as an unchangeable snapshot with the recipe and provenance that produced it; teaching assistants mark the submissions against a marking guide that students never see. Courses and assignments can be exported and imported as packages, so the platform's features are open while a course's content can remain its authors'. A class can also take part in a research study on learning, with each student's consent recorded as a separate, unticked choice and the data exported without names. These features are new in this version and have not yet been evaluated with students; a first course uses them in 2027.

\section{Discussion}\label{sec:discussion}

PRAYOGA turns the chain from a DFT run to Berry-phase and transport properties into one environment with one model format, interchangeable engines and three recipe files that reproduce a result. Its main value for research is that two engines can be run on the same model with the same inputs, with the comparison stored beside the result; the effects of method choice described above were found this way.

\textbf{Related tools.} Table~\ref{tab4} places PRAYOGA beside open tools that cover parts of the same chain. AiiDA with the aiida-wannier90 workflows automates Wannierisation at high throughput and records full provenance~\cite{Huber2020,Vitale2020,Qiao2023}, and AiiDAlab and Materials Cloud put such workflows behind a browser~\cite{Yakutovich2021,Talirz2020}. WannierTools~\cite{Wu2018} and PAOFLOW~\cite{Cerasoli2021} compute topological and transport properties from Wannier or projected-atomic-orbital Hamiltonians, and PythTB~\cite{PythTB} is a compact library for model Hamiltonians and Berry phases that is widely used in teaching. PRAYOGA is narrower than a workflow engine and wider than a single post-processing code: it runs the chain for one material at a time, accepts Slater–Koster as well as Wannier models, and runs more than one engine on the same model.

\begin{sidewaystable}
\caption{\textbf{PRAYOGA and related open tools.} – : not built in. Cells checked on 25 Nov 2026 against each code's documentation (WannierTools capabilities page; PAOFLOW repository, PyPI page and 2026 preprint; PythTB documentation; aiida-wannier90 and aiida-wannier90-workflows repositories).}\label{tab4}
\scriptsize
\begin{tabularx}{\textheight}{@{}>{\raggedright}p{0.1\textheight}XXXX>{\raggedright\arraybackslash}X@{}}
\toprule
\textbf{Tool} & \textbf{Interface} & \textbf{Models} & \textbf{Berry-phase and transport} & \textbf{Engines compared on one model} & \textbf{Record of a calculation} \\
\midrule
PRAYOGA & web application; Python package & Slater–Koster fits, Wannier90, textbook models, modifiers & 15 calculators (Table~\ref{tab2}) & native, WannierBerri, postw90 & three recipe files and the job record \\
AiiDA + aiida-wannier90-workflows; AiiDAlab, Materials Cloud & Python workflows; Jupyter-based web apps & automated Wannier functions (SCDM, projectability) & Wannier Hamiltonians at high throughput, for Wannier90 and other codes & – & AiiDA provenance graph \\
WannierTools & command line, input file & Wannier90 \_hr.dat (any model written in that format) & Wilson loops, Z₂ and Chern numbers, surface states, Weyl points, AHC, magnetoresistance & – & input file \\
PAOFLOW & Python package & projected atomic orbitals from Quantum ESPRESSO; analytical tight-binding models & Berry curvature, AHC, SHC, Z₂, Boltzmann transport & – & script \\
PythTB & Python library & user-defined tight-binding models & Berry phases and curvature, Chern numbers, Wilson loops & – & script \\
\bottomrule
\end{tabularx}
\end{sidewaystable}

\textbf{Limitations.} Version 1.0 runs Quantum ESPRESSO only; VASP for groups with their own licence is planned. It does not symmetrise WannierBerri results, because the library that provides the symmetry analysis cannot be combined with WannierBerri's licence in one program. Large Wannier models need memory: the 128-function EuMn₂Bi₂ model's anomalous Hall calculation used 14.4 GB on a 48 × 48 × 12 mesh. Jobs run on the server's own workers; submission to a batch cluster is not yet supported. The Slater–Koster confidence grades are calibrated on single-element positive controls (Fe, Pt) and one negative control (Mn₃Ir); the orbital-character grade still needs a multi-element calibration.

\textbf{Outlook.} The code base already contains a non-equilibrium Green's function module built on Kwant~\cite{Groth2014}: transmission, Landauer current–voltage curves, local densities of states and self-consistent NEGF–Poisson calculations with gates and mean-field Hubbard magnetism, on Slater–Koster and Wannier models. The next stage turns it into device classes (transistors, magnetic tunnel junctions, resistive memories, heterostructures, quantum dots) that take their material from a Properties project through a versioned material card.

\section{Methods}\label{sec:methods}

\textbf{Implementation.} The computing core \texttt{prayoga-\allowbreak{}core} is written in Python with NumPy and SciPy~\cite{Harris2020,Virtanen2020}; structures are read with pymatgen~\cite{Ong2013} and magnetic point groups for the symmetry check are found with spglib~\cite{Togo2024}. The server uses FastAPI, SQLAlchemy with PostgreSQL 16, Celery with Valkey 8, Keycloak for accounts and Caddy for HTTPS; the front end uses React, TypeScript, Mantine and Plotly. Quantum ESPRESSO 7.5 (with libxc, without HDF5) and Wannier90 3.1.0 (MPI) are compiled from source in the worker image and run as separate programs. Slater–Koster fitting uses SKFitter 1.1.4~\cite{SKFitter} (AGPL-3.0-or-later), installed from PyPI.

\textbf{Server and workers.} The browser talks over HTTPS to the API server, which checks the user's sign-in (OpenID Connect) and the resources a job may use, and stores projects, files and jobs in the database (Fig.~\ref{fig1}b). Background workers take jobs from the queue: a general worker for models and properties, and one with Quantum ESPRESSO and Wannier90 for the DFT, Wannier and postw90 steps. \texttt{prayoga-\allowbreak{}core} also runs without the server, from a script or the command line. The same Docker Compose files bring the stack up on a laptop or a group server; no part needs a GPU.

\textbf{Jobs and provenance.} Before a job is accepted, its size is estimated (k-points, bands, orbitals, mesh, memory) and checked against the resources configured by the administrator; a refused job names the limit. Each result records the PRAYOGA version, the versions of the external codes, the engine and route, every input the engine used, a 16-character fingerprint of the model as loaded (it changes with the model file's format marker, so it is compared only between runs of one version) and, for recipe runs, the recipe's hash, its position in the recipe and the outcome of each check. On the reference workstation of Table~\ref{tab3}, one EuMn₂Bi₂ order (anomalous and spin Hall conductivity and Boltzmann transport for 128 spinor Wannier functions) takes 53–66 minutes and at most 15\,GiB on the Properties worker, and the phonon examples of Table~\ref{tabph} take 2.4–5.3 minutes on 4 processes, apart from bcc Fe (81 minutes).

\textbf{DFT calculations.} The DFT module writes Quantum ESPRESSO inputs from the recipe (self-consistent run, bands along the path, \texttt{projwfc.\allowbreak{}x} projections) with pseudopotentials from the SSSP~\cite{Prandini2018} and PseudoDojo~\cite{vanSetten2018} libraries, checks the recipe before it runs (cell, magnetic set-up, size, memory and an estimate of the run time), and reads the band energies, Fermi energy, projections and, for magnetic runs, the converged site moments back. The illustrative runs, at the experimental lattices, reproduce the published PBE band gaps they are checked against within 0.13\,eV (Si 0.575, diamond 4.145, GaAs 0.537, MgO 4.723, ZnO 0.803, monolayer MoS₂ 1.794 and Bi₂Se₃ 0.316\,eV, with spin–orbit coupling for Bi₂Se₃), and the PBE+U gap of 3.12\,eV and moment of 1.68\,$\mu_\mathrm{B}$ of antiferromagnetic NiO and the moment of 2.30\,$\mu_\mathrm{B}$ of bcc Fe lie within the published ranges; each example's guide gives its reference and the measured value, which semilocal DFT underestimates for the gaps (Si 1.17\,eV) (\texttt{examples/\allowbreak{}dft/\allowbreak{}dft-si}, \texttt{dft-\allowbreak{}c}, \texttt{dft-\allowbreak{}gaas}, \texttt{dft-\allowbreak{}mgo}, \texttt{dft-\allowbreak{}zno}, \texttt{dft-\allowbreak{}mos2}, \texttt{dft-\allowbreak{}bi2se3}, \texttt{dft-\allowbreak{}nio}, \texttt{dft-\allowbreak{}fe}).

\textbf{Phonon calculations.} DFPT runs use \texttt{ph.x} with \texttt{tr2\_ph} = $10^{-16}$ for MgO and the default otherwise, \texttt{q2r.x} with the crystal acoustic sum rule and \texttt{matdyn.x} for the path and a 20 × 20 × 20 mesh for the density of states. Finite-displacement runs use phonopy 4.13.0 with phonors 0.9.0 and symfc 1.9.0 (displacement 0.01\,Å); each displaced supercell is a separate job part, and the forces of each part are stored so that the force constants can be rebuilt. The Si and MgO examples use fixed occupations, an 8 × 8 × 8 SCF mesh and $10^{-12}$\,Ry convergence; Fe and Ni use Marzari--Vanderbilt smearing of 0.02\,Ry and a 16 × 16 × 16 mesh. Pseudopotentials and cut-offs (wavefunctions / density, in Ry): Si, the pslibrary ultrasoft \texttt{Si.\allowbreak{}pbe-\allowbreak{}n-\allowbreak{}rrkjus\_\allowbreak{}psl.\allowbreak{}1.0.0}, 30 / 240; MgO, the pslibrary PAW \texttt{Mg.\allowbreak{}pbe-\allowbreak{}n-\allowbreak{}kjpaw\_\allowbreak{}psl.\allowbreak{}0.3.0} and \texttt{O.\allowbreak{}pbe-\allowbreak{}n-\allowbreak{}kjpaw\_\allowbreak{}psl.\allowbreak{}0.1}, 50 / 400; Fe, the pslibrary PAW \texttt{Fe.\allowbreak{}pbe-\allowbreak{}spn-\allowbreak{}kjpaw\_\allowbreak{}psl.\allowbreak{}0.2.1}, 90 / 1080, all three from SSSP 1.3.0 PBE efficiency~\cite{Prandini2018}; Ni, a GBRV ultrasoft pseudopotential, 50 / 400. The finite-displacement examples use the same files and cut-offs as the DFPT ones.

\textbf{Wannier runs.} From a recipe, PRAYOGA runs \texttt{pw.\allowbreak{}x} (self-consistent and non-self-consistent on the full Monkhorst–Pack mesh without symmetry), \texttt{wannier90.\allowbreak{}x -\allowbreak{}pp}, \texttt{pw2wannier90.\allowbreak{}x} and \texttt{wannier90.\allowbreak{}x} from the Wannier recipe; spinor runs also write the \texttt{.\allowbreak{}spn}. The model is built from \texttt{\_\allowbreak{}hr.\allowbreak{}dat} with the Wigner–Seitz degeneracies and shifts (\texttt{use\_\allowbreak{}ws\_\allowbreak{}distance}), and spinor models carry σ(R) in the same R list. The band check compares the model with the DFT bands along the recipe's path inside the frozen window.

\textbf{Property calculations.} Meshes are Monkhorst–Pack grids; on the native engine, adaptive refinement adds a finer sub-mesh around k-points where the Berry curvature of single bands is large, while WannierBerri refines whole shifts of its FFT grid and postw90 only around grid points (Hot spots and refinement). On the native engine, finite temperature is a sum with Fermi–Dirac weights at each requested energy, and the Bloch sums for H, ∂H and n·σ share one phase matrix and are evaluated as a single matrix product over all k-points and lattice vectors, about 20 times faster than a tensor contraction on a 72-orbital model with 729 lattice vectors. On WannierBerri, the Fermi-sea quantities are computed at T = 0 on an evenly spaced energy grid of spacing kT/100 (at least kT/20) and convolved with −∂f/∂E, which agrees with the native finite-temperature sum to about 10⁻⁴. SHC tensors are stored in full (3 × 3 × 3, index order [current, field, spin]). Native Boltzmann transport evaluates band velocities analytically (from the diagonal of U†∂H/∂k U, with degenerate bands rotated to a gauge-independent basis) on a uniform k-mesh, bins them into the transport distribution $\Sigma_{ab}(E)$ as a histogram on an energy grid of step 0.005 eV (optional Gaussian smearing, off by default), as in BoltzWann~\cite{Pizzi2014}, and integrates the Onsager coefficients with the exact −∂f/∂E weight over μ ± 40 $k_{BT}$. The postw90 engine runs BoltzWann itself with the same grid step. The bcc Fe benchmark is the wannier-iron-soc example (8³ Wannierisation, PseudoDojo fully relativistic pseudopotential, 16³ self-consistent mesh); the Pt model uses PseudoDojo's fully relativistic norm-conserving pseudopotential, so that the Ryoo matrices can be written.

\textbf{Energy grids at zero temperature.} A Fermi-sea sum at T = 0 bins each state on the energy grid, and the binning assumes evenly spaced energies. A grid made uneven by adding $E_{\mathrm{F}}$ to a regular list leaves the values at and below $E_{\mathrm{F}}$ unchanged and shifts every value above it by one grid step, an error of about one step times the local slope of σ(E); for the Haldane model on a 0.02 eV grid it reaches 13\% of the largest |σ| (Fig.~\ref{figS1} in Appendix~\ref{app:supp}). PRAYOGA therefore computes on an evenly spaced grid and reads the requested energies back. An audit of the Windows reference stack found none of its 63 recorded anomalous and spin Hall calculations affected; the live server's records are audited the same way when it moves to v1.0.0.

\textbf{WannierBerri as a separate program.} WannierBerri and its file reader fortio are licensed under the GPL version 2 only, which cannot be combined with the AGPL in one program. PRAYOGA therefore runs WannierBerri in a separate program, \texttt{prayoga-\allowbreak{}wb} (GPL-2.0-or-later), started by each worker on first use and kept between jobs; the two exchange only JSON messages and files. PRAYOGA writes the model as a \texttt{\_\allowbreak{}tb.\allowbreak{}dat} with centres and σ(R), or names the Wannier run's postw90 files, and the program returns the result arrays with a record of the mesh, the memory plan and the versions. Run this way, WannierBerri 26.11 reproduces the in-process WannierBerri 1.8 when the FFT batch is the same: for EuMn₂Bi₂ O2, $\sigma_{yz}$($E_{\mathrm{F}}$) = −57.1111 S/cm in both, with at most 7 × 10⁻⁸ S/cm difference over $E_{\mathrm{F}}$ ± 1.5 eV. For the O0 spin Hall tensor, whose 1.8 reference did not record its batch, the two agree to 0.5 (ħ/e) S/cm RMS within ±0.5 eV, and the O2 spin Hall run at a threshold of 10⁻⁴ eV (8 × 8 × 3 batches) matches the 1.8 run exactly (Table~\ref{tab1}). A cancelled job's program is stopped, or killed after 10 s, and only that job fails. The symmetry library irrep (GPL-3.0)~\cite{Iraola2022} is kept out of the program, which is why v1.0 does not symmetrise; a test fails if it is ever loaded. Adaptive refinement subdivides whole FFT batches, so the batch layout is recorded with every result and a recipe can pin it (\texttt{wb\_\allowbreak{}fft\_\allowbreak{}batch}); the EuMn₂Bi₂ O2 anomalous Hall values use 16 × 16 × 6 batches and the spin Hall values 8 × 8 × 3; all four EuMn₂Bi₂ recipes pin the batch of their regression calculations: 8 × 8 × 3 for O0, O1 and O3, and for O2 16 × 16 × 6 (anomalous Hall) and 8 × 8 × 3 (spin Hall).

\textbf{Symmetry check.} Every unsymmetrised anomalous or spin Hall result carries an automatic symmetry check. PRAYOGA finds the magnetic point group with spglib~\cite{Togo2024}, from the converged moments of the DFT run where available, lists the components the group forbids with their largest value, and compares the residual |σ − Pσ|, with P the projection onto the symmetric tensor, with the scale of the allowed components; within ±0.5 eV of $E_{\mathrm{F}}$ and at a recipe's check energies, the result carries a warning when a forbidden value or the residual exceeds both 10\% of the allowed scale and 10 S/cm ((ħ/e) S/cm for spin Hall), and a Properties recipe can require the check (check kind \texttt{symmetry}). For the spin Hall conductivity the check covers the intrinsic, T-even part only. It was validated on the four EuMn₂Bi₂ orders, Pt and bcc Fe: for O0 it gives the same 10 allowed components as an earlier symmetrised run, and it flags the O2 run at 10⁻³ eV.

\textbf{Licensing.} PRAYOGA is distributed under the GNU Affero General Public License v3.0 or later, © 2026 Indian Institute of Technology Bombay; every source file carries an SPDX header, checked by a test. The example and test data are licensed under CC BY 4.0 (files from other codes keep their own licence, listed in \texttt{DATA\_\allowbreak{}LICENSE.\allowbreak{}md}). Quantum ESPRESSO, Wannier90 and \texttt{prayoga-\allowbreak{}wb} are separate programs shipped side by side; the images carry their licences, a list of every included package with its licence, and the written source offer for the GPL binaries. IIT Bombay approved PRAYOGA for open-source release, and a copyright application was filed with the Copyright Office, Government of India, on 30 Dec 2026 (Diary No.\ SW-62720/2026-CO).

\textbf{Testing.} The repository's test suites run on Linux and Windows in continuous integration. On the v1.0.0 release (tag v1.0.0) on Windows, 1184 tests of the core pass (58 skipped), 678 of the server (134 skipped), 33 of the WannierBerri driver (1 skipped) and 556 of the front end (88 files), and the front end's TypeScript type check is clean. Slow tests run every illustrative example and its checks. Each WannierBerri comparison in Table~\ref{tab1} is also a test, run with the real Wannier files where they are available.

\textbf{Use of AI tools.} The authors used Claude (Anthropic), under their direction, to draft and revise the text of this article, to write the scripts that make the figures from the saved data, and to check the references against their sources. Claude was also used to help write and test parts of the PRAYOGA source code; the authors designed the software, reviewed every change and ran the test suites described above. The authors checked all content, numbers and references and take full responsibility for the article and the code.

\section{Conclusion}\label{sec:conclusion}

PRAYOGA puts the chain from a DFT calculation to phonons and to Berry-phase and transport properties into one environment with one model format, interchangeable engines, two phonon methods and three recipe files that reproduce a result. Running two engines, or two methods, on the same input and storing the comparison beside the result showed where method choices change an answer: position terms, spin-current definitions, symmetrisation, degeneracy thresholds, meshes and FFT batches for Berry-phase quantities, and supercell commensurability for phonons. The same installation serves research groups and classes. The next release turns the code base's NEGF module into device classes that take their material from a Properties project.

\section*{Acknowledgements}
PRAYOGA is supported by the Quantum Materials and Devices Hub, National Quantum Mission, Department of Science and Technology, Government of India.

\paragraph{Author contributions}
S.K. designed and wrote PRAYOGA, ran the calculations and wrote the manuscript. B.M. supervised the project and revised the manuscript.

\paragraph{Funding information}
B.M. acknowledges funding from the Department of Science and Technology (DST), Government of India (GoI), under the National Quantum Mission (NQM), through Grant no. DST/QTC/NQM/QMD/2024/4, the Institute of Eminence Grant from IIT Bombay, through Grant no. RD/0523-IOE00I0-139 and the Inani Chair Professorship fund, through Grant No. DO/2024-INAN/001-001. S.K. acknowledges funding from DST, GoI under the NQM and the Swasth Research Fellowship.

\paragraph{Competing interests}
PRAYOGA is distributed under the GNU Affero General Public License v3.0 or later. The authors declare no known competing financial interests or personal relationships that could have appeared to influence the work reported in this paper.

\paragraph{Data availability}
The EuMn₂Bi₂ data set is deposited at Zenodo under CC BY 4.0 (\href{https://doi.org/10.5281/zenodo.25827556}{doi:10.5281/zenodo.25827556})~\cite{EuMn2Bi2Data}: for each magnetic order O0–O3, the DFT, Wannier and Properties recipes, the Wannier run with its postw90 files (\texttt{.\allowbreak{}chk}, \texttt{.\allowbreak{}eig}, \texttt{.\allowbreak{}mmn}, \texttt{.\allowbreak{}nnkp}, \texttt{.\allowbreak{}spn}; about 2.4 GB per order), the model file with its SHA-256 hash, and the result files of the Properties recipes; for O2 also the symmetrised anomalous Hall run behind the +93.4 S/cm value (server run of 13 Nov 2026, made with a pre-release PRAYOGA version that used irrep). The same deposit holds the recipes, model files and results behind Table~\ref{tab1} and Figs.~\ref{fig3}--\ref{fig6} and the scripts that make the figures from them. The illustrative projects, their recipes and reference results are part of the code repository, where example and test data are licensed under CC BY 4.0 (files from other codes keep their own licence) and the program under AGPL-3.0-or-later. The phonon examples, with their recipes, \texttt{qe\_\allowbreak{}phonons.\allowbreak{}json} results and \texttt{.dyn} or force files, are part of the code repository.

\paragraph{Code availability}
PRAYOGA v1.0.0 is open source under the GNU Affero General Public License v3.0 or later at \url{https://github.com/prayoga-qp/prayoga}; the version reviewed here is archived at Zenodo (\href{https://doi.org/10.5281/zenodo.25827351}{doi:10.5281/zenodo.25827351})~\cite{PRAYOGAv100}. It is published from its release tag by trusted publishing: on PyPI as \texttt{prayoga}, \texttt{prayoga-\allowbreak{}core} and \texttt{prayoga-\allowbreak{}wb} (the separate WannierBerri program, GPL-2.0-or-later, in the same repository), and as container images at \texttt{ghcr.\allowbreak{}io/\allowbreak{}prayoga-\allowbreak{}qp}. The repository's example and test data are licensed under CC BY 4.0, except files from other codes that keep their own licence (\texttt{DATA\_\allowbreak{}LICENSE.\allowbreak{}md}). SKFitter 1.1.4, the version PRAYOGA v1.0.0 pins, is on PyPI as skfitter==1.1.4 (AGPL-3.0-or-later) and at \url{https://github.com/sundeep-kapila/skfitter} (tag v1.1.4); an earlier release (1.0.0rc5) is archived at Zenodo (\href{https://doi.org/10.5281/zenodo.23719846}{doi:10.5281/zenodo.23719846}). A hosted instance runs at \url{https://prayoga-qp.in}.

\begin{appendix}
\numberwithin{equation}{section}

\section{Supplementary figure and table}\label{app:supp}
\begin{figure}[tbp]
\centering
\renewcommand{\thefigure}{A.1}
\includegraphics[width=\textwidth]{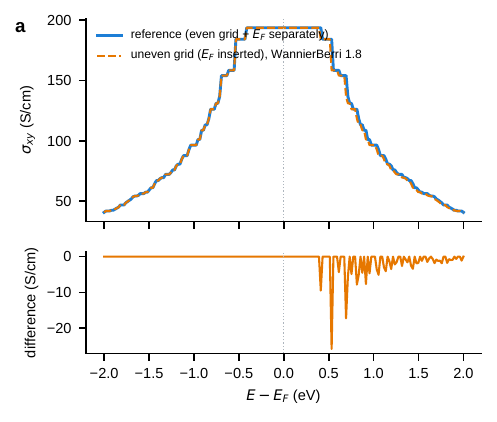}
\caption{\textbf{Zero-temperature anomalous Hall conductivity on an uneven energy grid.} Haldane model (t₁ = −2.7 eV, t₂ = 0.1 eV, φ = π/2, M = 0.1 eV, a = 2.46 Å, $E_{\mathrm{F}}$ = 0), $\sigma_{xy}$ from WannierBerri 1.8.0 (in-process, \emph{tb} route), 48 × 48 × 1 k-mesh without refinement, kT = 0, on 200 evenly spaced energies from −2 to 2 eV with $E_{\mathrm{F}}$ inserted (201 points, step 0.0201 eV; dashed) and on the even list and $E_{\mathrm{F}}$ computed separately (solid). Lower panel: the difference, zero at and below $E_{\mathrm{F}}$; the largest is 25.80 S/cm at +0.533 eV (158.53 vs 184.33 S/cm), 13.3\% of the largest |σ| (193.80 S/cm). Script: \texttt{scripts/\allowbreak{}figS1\_\allowbreak{}kt0\_\allowbreak{}grid.\allowbreak{}py} (WannierBerri 1.8.0 in a separate environment; to be renamed figS1).}\label{figS1}
\end{figure}

\begin{sidewaystable}
\renewcommand{\thetable}{A.1}
\caption{\textbf{The 14 illustrative Slater–Koster fits.} Per example (in the order of the course): the DFT code, the number of parameters and how many end at a bound, and the band error: RMSE over the fitted window, at the labelled high-symmetry points, and within 0.5 and 1 eV of $E_{\mathrm{F}}$, all in meV. From each example's reference report (\texttt{examples/\allowbreak{}skfitter/\allowbreak{}*/\allowbreak{}reference\_\allowbreak{}report.\allowbreak{}json} at main a560b4d; reports made with SKFitter 1.1.3), written by \texttt{scripts/\allowbreak{}tableS1\_\allowbreak{}sk\_\allowbreak{}references.\allowbreak{}py}.}\label{tabS1}
\small
\begin{tabular}{@{}llrrrrrr@{}}
\toprule
\textbf{Example} & \textbf{DFT} & \textbf{Parameters} & \textbf{At a bound} & \textbf{RMSE} & \textbf{Symmetry points} & \textbf{±0.5 eV} & \textbf{±1 eV} \\
\midrule
Graphene-Basic & VASP & 5 & 1 & 46.9 & 12.8 & 5.0 & 15.4 \\
Graphene-Spin-Orbit & QE & 19 & 5 & 128.8 & 141.0 & 6.8 & 20.2 \\
Graphene-Rashba & QE & 19 & 5 & 125.4 & 136.2 & 12.7 & 20.1 \\
hBN-Valley & QE & 14 & 4 & 19.0 & 12.3 & 3.6 & 8.7 \\
Graphene-on-hBN & QE & 20 & 0 & 74.1 & 18.1 & 3.5 & 14.4 \\
Platinum-SOC & VASP & 25 & 6 & 101.2 & 133.2 & 171.4 & 143.3 \\
Platinum-SOC-QE & QE & 45 & 1 & 27.5 & 35.2 & 16.3 & 22.5 \\
Iron-Magnetic & VASP & 27 & 5 & 143.2 & 155.2 & 81.8 & 91.8 \\
Iron-SOC-QE & QE & 47 & 0 & 199.8 & 216.7 & 24.0 & 38.8 \\
Cerium-f & QE & 16 & 0 & 182.6 & 216.7 & 82.8 & 85.3 \\
Ceria-f & QE & 19 & 0 & 125.2 & 113.3 & 164.5 & 88.8 \\
MoS2-TMDC & VASP & 34 & 7 & 115.1 & 98.0 & 104.9 & 78.2 \\
MnTe-Altermagnet & VASP & 14 & 1 & 137.6 & 139.4 & 165.0 & 216.6 \\
EuMn2Bi2-Magnetic-f & VASP & 26 & 2 & 158.1 & 186.7 & 361.7 & 256.9 \\
\bottomrule
\end{tabular}
\end{sidewaystable}
\FloatBarrier

\end{appendix}

\bibliography{refs}

\end{document}